\documentclass[aps,
prb,
reprint,
nofootinbib,
]{revtex4-2}

\usepackage{graphicx}
\usepackage{physics}
\usepackage{amsthm,amssymb,mathrsfs}
\usepackage{bm}
\usepackage{hyperref} 
\usepackage{xcolor}
\hypersetup{colorlinks=true,allcolors=blue}
\usepackage{slashed}

\usepackage[inline]{enumitem}

\let\temp\phi
\let\phi\varphi
\let\varphi\temp

\newcommand{\iu}{\mathrm{i}} % imaginary unit
\newcommand{\e}{\mathrm{e}} % exponent

\newcommand{\DD}{\mathscr{D}} % Path integral measure
\newcommand{\D}{\mathrm{d}} % Differential
\providecommand{\ZZ}{\mathbb{Z}} % Integers
\DeclareMathAlphabet{\mathdutchcal}{U}{dutchcal}{m}{n}
\SetMathAlphabet{\mathdutchcal}{bold}{U}{dutchcal}{b}{n}
\DeclareMathAlphabet{\mathdutchbcal}{U}{dutchcal}{b}{n}

\providecommand{\h}{\mathdutchcal{h}}
\providecommand{\g}{\mathdutchcal{g}}

\let\v\temp % 
\let\temp\vv
\let\v\relax
\newcommand{\v}[1]{\ensuremath{\mathbf{#1}}} % vector
\makeatletter
\newcommand*{\coloneqq}{\mathrel{\rlap{%
			\raisebox{0.28ex}{$\m@th\cdot$}}%
		\raisebox{-0.28ex}{$\m@th\cdot$}}%
	=}
\newcommand*{\eqqcolon}{=\mathrel{\rlap{%
			\raisebox{0.28ex}{$\m@th\cdot$}}%
		\raisebox{-0.28ex}{$\m@th\cdot$}}%
}
\makeatother

\makeatletter
\newcommand*{\rom}[1]{\expandafter\@slowromancap\romannumeral #1@}
\makeatother

\begin{document}
	
	\title{Thermal drag from emergent gauge fields in topological Mott insulators}
	
	\author{Sondre Duna Lundemo} 
	\affiliation{Center for Quantum Spintronics, Department of Physics, Norwegian University of Science and Technology, NO-7491 Trondheim, Norway}
	
	\author{Asle Sudb\o}
	\email[Corresponding author: ]{asle.sudbo@ntnu.no}
	\affiliation{Center for Quantum Spintronics, Department of Physics, Norwegian University of Science and Technology, NO-7491 Trondheim, Norway}
	
	\date{\today} 
	
	\begin{abstract}
		Three-dimensional topological Mott insulators are putative fractionalized topological phases of matter with gapless surface modes of spinons interacting with an emergent $\mathrm{U}(1)$ gauge field in the bulk.
		The fluctuations of the gauge field leave signatures in the transport properties of the surface spinons, which may be used to tell this phase apart from the weakly interacting topological insulator.
		We derive a consistent theory of surface thermal transport in this system based on a Gaussian-level treatment of the gauge-field fluctuations in linear response.
		This is used to compute the thermal drag resistivity between the two surfaces of the topological Mott insulator, which is found to exhibit a nonmonotonic dependence on temperature.
		We discuss to what extent this temperature dependence can be read as evidence for fractionalization.  
	\end{abstract}
	
	\maketitle 
	
	\section{Introduction}\label{sec:intro}
	
	The Mott insulator is the canonical example of a strongly correlated electronic system, evading a description in terms of band theory owing to the fractionalization of the electron into more fundamental degrees of freedom \cite{Mott-Mott-MetalInsulatorTransitions-2004,Maciejko-Fiete-FractionalizedTopologicalInsulators-2015}.	
	One way to describe the Mott insulator is to use the slave-rotor construction \cite{Florens-Georges-QuantumImpuritySolvers-2002,Florens-Georges-SlaverotorMeanfieldTheories-2004,Lee-Lee-U1GaugeTheory-2005}, which starts with expressing the creation operator of the electron as $c_{i\sigma}^{\dagger} = \e^{\iu\theta_i} f_{i\sigma}^{\dagger}$ where $\e^{\iu\theta_i}$ is the raising operator of the charge degree of freedom and $f_{i\sigma}^{\dagger}$ is the spinon creation operator.
	To preserve the local Hilbert space, $\sum_{\sigma} f_{i\sigma}^{\dagger} f_{i\sigma}^{\mathstrut} - 1$ is constrained to the local charge density, leading to an emergent $\mathrm{U}(1)$ gauge structure.
	%This rewriting has been applied to Hubbard models to describe how a metal transitions into a Mott-insulator. 
	For a small Hubbard interaction strength the rotor is condensed $\langle \e^{\iu \theta_i} \rangle \neq 0$, making the electron and spinon spectra qualitatively coincide.
	Beyond a critical interaction strength the rotor disorders $\langle \e^{\iu \theta_i} \rangle = 0$ and acquires a gap, effectively freezing the charge fluctuations and leaving a spinon Fermi surface.
    This marks the Mott transition.
	The resulting low-energy physics is, however, only faithfully described once the gauge-field fluctuations corresponding to the emergent $\mathrm{U}(1)$ gauge structure are included \cite{Lee-Nagaosa-GaugeTheoryNormal-1992,Rantner-Wen-ElectronSpectralFunction-2001,Wen-Wen-QuantumOrdersSymmetric-2002,Hermele-Wen-Stability$U1$Spin-2004,Lee-Wen-DopingMottInsulator-2006,Nogueira-Nogueira-DeconfinedQuantumCriticality-2008}.
	
	When combined with the physics of strong spin-orbit coupling, strongly correlated electrons may display completely new facets \cite{Maciejko-Fiete-FractionalizedTopologicalInsulators-2015,Witczak-Krempa-Balents-CorrelatedQuantumPhenomena-2014}. 
	Among these are novel phases of matter such as fractionalized topological insulators \cite{Pesin-Balents-MottPhysicsBand-2010,Maciejko-Fiete-FractionalizedTopologicalInsulators-2015,Witczak-Krempa-Balents-CorrelatedQuantumPhenomena-2014,Witczak-Krempa-Kim-GaugefieldFluctuations3D-2010}, axion insulators \cite{Go-Kim-CorrelationEffects3D-2012,Wan-Savrasov-ComputationalDesignAxion-2012}, chiral spin liquids \cite{Machida-Sakakibara-TimereversalSymmetryBreaking-2010,Laughlin-Laughlin-RelationshipHighTemperatureSuperconductivity-1988,Baskaran-Anderson-GaugeTheoryHightemperature-1988,Wen-Zee-ChiralSpinStates-1989} and even non-BCS superconductors \cite{Paoletti-Konig-TopologicallyEnabledSuperconductivity-2025,Shi-Senthil-DopingFractionalQuantum-2025}.
	The topological Mott insulator (TMI) belongs to the first class of materials and is an elusive phase of matter wherein the electrons of a topological insulator (TI) fractionalize due to the loss of phase-coherence in the rotor degrees of freedom \cite{Pesin-Balents-MottPhysicsBand-2010,Witczak-Krempa-Kim-GaugefieldFluctuations3D-2010,Witczak-Krempa-Balents-CorrelatedQuantumPhenomena-2014,Maciejko-Fiete-FractionalizedTopologicalInsulators-2015}.
	If $\langle \cos(\theta_i - \theta_j) \rangle \neq 0$ on links $(i,j)$ in the phase-disordered state, the spinons may inherit the spectrum of the electrons in the non-interacting theory and consequently appear as gapless excitations on the surface of these systems.
	Indeed, this was shown to be the case in the slave-rotor mean-field theory considered in Ref.~\cite{Pesin-Balents-MottPhysicsBand-2010}. 
	The resulting state is a peculiar three-dimensional quantum spin liquid whose low-energy theory features gapless surface spinons interacting with an emergent $\mathrm{U}(1)$ gauge field in the bulk.
	Because of its three-dimensional nature it evades the confinement induced by monopole proliferation in $(2+1)$-dimensional compact $\mathrm{U}(1)$ gauge theories \cite{Polyakov-Polyakov-QuarkConfinementTopology-1977,Kleinert-Sudbo-DeconfinementTransitionThreeDimensional-2002,Kleinert-Sudbo-KosterlitzThoulessDeconfinement-2003}.
	As with other spin liquids, however, predicting experimental signatures of this state is complicated by the fact that fluctuations are needed to even qualitatively describe it.
	
	In this paper we propose a transport signature of the TMI that derives from the peculiar mixed-dimensional character of its low-energy fluctuations. 
	Specifically, we calculate the temperature dependence of the thermal drag resistivity between the two surfaces of a three-dimensional TMI slab mediated by the emergent gauge field. 
	While the TMI surface is electrically insulating, in contrast to that of the conventional TI, both have surfaces that conduct heat well due to their gapless fermionic surface states \cite{Pesin-Balents-MottPhysicsBand-2010,Witczak-Krempa-Kim-GaugefieldFluctuations3D-2010}.
	In the TMI, however, the emergent gauge field propagating through the bulk may couple the two surfaces, so that a temperature gradient on one drives a heat current on the other, resulting in a finite thermal drag resistivity.
	This effect only appears once the fluctuations that restore the emergent $\mathrm{U}(1)$ gauge structure are included on top of the saddle-point slave-rotor theory.
    %In particular, this results in a thermal drag resistivity that is maximal at a crossover temperature that scales as the squared inverse thickness of the TMI.
    Similar transport probes of other spin liquids have been suggested by Refs.~\cite{Mazzilli-Konig-DragResistanceMediated-2023,Werman-Berg-SignaturesFractionalizationSpin-2018}, while thermal drag was considered in a different context in Ref.~\cite{Levchenko-Andreev-FluctuationdrivenThermalTransport-2022}.
    
	We present our results in a self-contained functional-integral framework from which one can calculate both this thermal drag as well as the surface thermal transport of this system.
	This treatment reveals that the latter requires many more diagrams besides the familiar Gaussian-level diagrams first introduced in the theory of superconducting fluctuations \cite{Aslamazov-Larkin-EffectFluctuationsProperties-1968,Larkin-Varlamov-TheoryFluctuationsSuperconductors-2005,Boyack-Boyack-RestoringGaugeInvariance-2018,Lundemo-Sudbo-FluctuationConductivityUltraclean-2026b}, most of which derive from the non-local coupling between the spinons and the transverse gauge-field fluctuations. 
	Since this is a generic feature of many interacting theories, this formalism may prove useful beyond the present context.
	
	%\newpage
	
	The rest of the paper is structured as follows.
	In Sec.~\ref{sec:effective_action} we introduce the model for the TMI, following Ref.~\cite{Witczak-Krempa-Kim-GaugefieldFluctuations3D-2010}, and derive the effective Gaussian-fluctuation action. 
	In Sec.~\ref{sec:thermal_response} we derive the surface thermal currents in linear response theory and show that the total current satisfies the Ward identity that follows from energy conservation.
	In Sec.~\ref{sec:thermal_drag} we extract the thermal drag resistivity from the response kernel derived in the previous section and compute its temperature dependence. 
	A summary with conclusions is presented in Sec.~\ref{sec:conc}. 
	We use units in which $\hbar=k_B=1$.
	
	\section{Effective action}\label{sec:effective_action}
	
	\subsection{Model of a topological Mott insulator}\label{sec:model}
	
\begin{figure}[htb]
		\centering
		\includegraphics[width=\columnwidth]{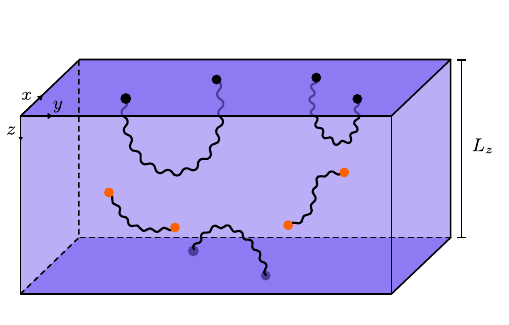}
		\caption{Schematic figure based on Fig.~1 in Ref.~\cite{Witczak-Krempa-Kim-GaugefieldFluctuations3D-2010} for the TMI. 
		The surface spinons are illustrated as black dots, the bulk spinons as orange dots and the gauge-field fluctuations as wiggly lines.
		}
		\label{fig:schematic_figure}
	\end{figure}

	We consider the model for the TMI introduced by Ref.~\cite{Witczak-Krempa-Kim-GaugefieldFluctuations3D-2010}.
	The Euclidean action of the theory reads
	\begin{subequations}
		\begin{equation}\label{eq:action_bare}
			S[\bar{\psi},\psi,A] \coloneqq \int \D^2 r \int_{0}^{\beta}\D \tau \, \bigg[ \mathcal{L}_{\psi}  + \int_{0}^{L_z} \D z \, \mathcal{L}_{\mathrm{M}} \bigg],
		\end{equation}
		where
		\begin{align}\label{eq:L_psi}
			\mathcal{L}_{\psi} &\coloneqq \sum_{\alpha=1,2} \Big\{ \psi^{\dagger}_{\alpha}(x) \left[ \partial_{\tau} - \iu g A_{0}(x,z_{\alpha}) - \mu_{\alpha} \right] \psi_{\alpha}(x)  \\
			&\hspace{0.5em}+ \psi^{\dagger}_{\alpha}(x) s_{\alpha} v_F \bm{\sigma}\cdot \left\{ \hat{\v{z}} \times \left[ -\iu \bm{\nabla} + g \v{A}(x,z_{\alpha}) \right] \right\}  \psi_{\alpha}(x)\Big\}, \notag
		\end{align}
		is the Euclidean Lagrangian of the gapless surface spinon described by the Grassmann-valued fields $\psi_{\alpha}(x) \coloneqq ( \psi_{\alpha\uparrow}(x) \, \psi_{\alpha\downarrow}(x) )^{\mathsf{T}}$ on the top $z_{1} = 0$ and bottom $z_{2} = L_z$ surfaces respectively,
		characterized by opposite helicities: $s_{1/2} = \pm$.
		Moreover, the spinons interact with the emergent $\mathrm{U}(1)$ gauge field $A_{\mu}(x,z)$ that propagates in the bulk according to the bare $3+1$-dimensional Lagrangian
		\begin{equation}\label{eq:L_Maxwell_bare}
			\mathcal{L}_{\mathrm{M}} \coloneqq \frac{1}{4 g_0^2} F_{\mu\nu} F^{\mu\nu}.
		\end{equation} 
	\end{subequations}
	Here we have used the notation $x^{\mu} \coloneqq (t, \v{r}) = (-\iu \tau, \v{r})$, where $\v{r}$ denotes the spatial coordinate of the surface while the vertical coordinate is denoted by $z$, according to the coordinate system of Fig.~\ref{fig:schematic_figure}.
	Moreover, $\mu_{\alpha}$ denotes the chemical potential at surface $\alpha$, $v_F$ the Fermi velocity and $g$ the dimensionless fermion-gauge field coupling constant. Summation over repeated spacetime indices is implied.
	%Here we have used a notation with the metric $g_{\mu\nu} = (1, -1,-1,-1)$, where $A^{\mu}= (-\iu A_0,\v{A}$) and $k^{\mu} = (k_0,\v{k}) = (\iu\omega_n,\v{k})$.
	The last term of the action is the bulk Maxwell action of the field-strength tensor $F_{\mu\nu} \coloneqq \partial_{\mu} A_{\nu} - \partial_{\nu} A_{\mu}$ with bare coupling constant $g_0$, which derives from integrating out the gapped spinons and rotors in the bulk \cite{Witczak-Krempa-Kim-GaugefieldFluctuations3D-2010}.
	A schematic illustration of the model is shown in Fig.~\ref{fig:schematic_figure}.	
	
	\subsection{Dimensionally reduced action}
	
	The first observation we can make is that the $z$-component of the gauge field does not couple to the surface spinons and moreover enters quadratically in the action.
	By writing
	\begin{align}
		\begin{split}
			\frac{1}{4} F_{\mu\nu}F^{\mu\nu} &= \frac{1}{2} (\epsilon_{\mu\nu\rho} \partial^{\nu} A^{\rho})(\epsilon^{\mu\lambda\sigma} \partial_{\lambda}A_{\sigma})  \\
			&+ \frac{1}{2}\left( \partial_{\mu} A_{z} - \partial_{z} A_{\mu} \right) \left( \partial^{\mu} A^{z} - \partial^{z} A^{\mu} \right),
		\end{split}
	\end{align}
	where it is understood that the indices $\mu,\nu,\dots$ on the right-hand side take values in $\{0,1,2\}$, we can complete the square and integrate out $A_z$.
	The resulting action depends only on the transverse part of the gauge field, satisfying $\partial_{\mu} A^{\mu} = 0$.
	Because of the finite chemical potential, however, the emergent Lorentz invariance of the theory is lost and using the Landau gauge is no longer the most convenient choice.
	Moreover, one of the consequences of a finite chemical potential is that the temporal gauge-field fluctuations are gapped, and can be discarded from the long-wavelength treatment.
	Following Ref.~\cite{Witczak-Krempa-Kim-GaugefieldFluctuations3D-2010}, we choose the Coulomb gauge $\bm{\nabla} \cdot \v{A} = 0$, leaving only the temporal components alongside the transverse spatial components, denoted by $A_{\perp}$.
	In the long-wavelength limit we can retain our focus on the latter.
	After reinstating the velocity of the spatially transverse emergent gauge field we then find the effective Lagrangian for the bulk given by 
	\begin{equation}\label{eq:L_perp}
		\mathcal{L}_{\perp}(A_{\perp},\partial A_{\perp}) = \frac{1}{2 g_{0}^2} \left[ - (\partial_0 A_{\perp})^2 + v^2 \left( \bm{\nabla} A_{\perp} \right)^2 \right],
	\end{equation}
	where the gradient above includes all three spatial directions.
	This form of the Lagrangian implies that $(g_0 g)^2/v$ is the dimensionless coupling strength of the gauge field.
	
	Our strategy now will be to derive an effective $2+1$-dimensional theory for the system, accounting for the propagation of the transverse gauge fields in the bulk.
	To this end, we follow Ref.~\cite{Witczak-Krempa-Kim-GaugefieldFluctuations3D-2010} and impose Neumann boundary conditions
	\begin{equation}
		\partial_{z} A_{\perp}(x,z)\bigr\lvert_{z=0,L_z} = 0.
	\end{equation}
	Note that the full Neumann boundary condition $F_{z\mu}\lvert_{z=0,L_z} = 0$ implies that the normal emergent electric field vanishes at the boundaries, consistent with the monopoles proliferating outside the TMI and therefore expelling electric fields.
	Under this condition, the gauge field can be expanded as
	\begin{equation}
		A_{\perp}(x,z) = \sum_{n=0}^{\infty} A_{\perp n}(x) \cos\left(\frac{\pi n z}{L_z}\right).  
	\end{equation}
	Inserting this in the bulk Lagrangian in Eq.~\eqref{eq:L_perp} and performing the integral over $z$ yields the dimensionally reduced action $S_{\perp}[A_{\perp}]$, which in the momentum-space representation reads
	\begin{equation}\label{eq:S_perp}
		S_{\perp}[A_{\perp}] = \frac{1}{2}\sum_{q} \sum_{n} A_{\perp n}(-q) \left[ - D_{0 n}^{-1}(q) \right] A_{\perp n}(q),
	\end{equation} 
	where
	\begin{equation}
		 -D^{-1}_{0 n}(q) = \frac{L_z}{2 g_0^2} (1 + \delta_{n,0}) \left[ - D_{M}^{-1}(q) + \left( \frac{v n \pi}{L_z} \right)^2 \right],
	\end{equation}
	and $-D_{M}^{-1}(q) = v^2 \v{q}^2 - q_0^2$ is the bare propagator.
	Here we are using the notation $q^{\mu} \coloneqq (q_0,\v{q}) = (\iu \Omega_n, \v{q})$, $\sum_{q} \coloneqq \sum_{\v{q}} \sum_{n\in\ZZ}$ and the symmetric Fourier transform convention where
	\begin{align}
		\phi(x) &= \frac{1}{\sqrt{\beta V}} \sum_{q} \e^{\iu q \cdot x} \phi(q),
	\end{align}
	and $q \cdot x \coloneqq \v{q} \cdot \v{r} - \omega_n \tau$. 
	From now on we will also use the short-hand notation $\int \D x \coloneqq \int \D^2 r \int_{0}^{\beta} \D\tau$ in the dimensionally reduced theory.
	
	Now, the spinons at the top surface interact with the dimensionally reduced field $a_{1}(x) = \sum_{n} A_{\perp n}(x)$, while those at the bottom interact with $a_{2}(x) = \sum_{n} (-1)^n A_{\perp n}(x)$.
	The bare action in Eq.~\eqref{eq:S_perp} defines a bare action for the field $a_{\alpha}(x)$ via the relation between the corresponding bare propagators
	\begin{equation}
		\mathcal{D}_{0,\alpha\beta}(x,x') = \sum_{n} D_{0n}(x,x') \times \begin{cases}
			(-1)^n & \alpha \neq \beta \\
			1 & \alpha = \beta.
		\end{cases}.
	\end{equation}
	Computing the summation over $n$ yields the bare action for the $\bm{a}(x) \coloneqq (a_{1}(x),a_{2}(x))$ fields, which in the momentum-space representation reads
	\begin{equation}
		S_{\perp}[\bm{a}] = \frac{1}{2} \sum_{q} \sum_{\alpha\beta} a_{\alpha}(-q) \left[ - \mathcal{D}_{0}^{-1}(q) \right]_{\alpha\beta} a_{\beta}(q),
	\end{equation}
	where the bare matrix propagator is given by
	\begin{equation}
		\begin{split}
			&\left[ - \mathcal{D}_{0}^{-1}(q) \right]_{\alpha\beta} \\[5pt]
			&\quad\quad= \frac{v^2 \abs{\v{q}}}{g_{0}^2} \begin{pmatrix}
				\coth\left( L_z \abs{\v{q}}\right) & - \csch\left( L_z \abs{\v{q}}\right) \\
				- \csch\left( L_z \abs{\v{q}}\right) & \coth\left( L_z \abs{\v{q}}\right)
			\end{pmatrix},
		\end{split}
	\end{equation}
	and we have approximated the bare Maxwell propagator as $-D_{M}^{-1}(q) \approx v^2 \v{q}^2$,  anticipating that the $\Omega_n^2$ term will be deemed irrelevant once the Gaussian-fluctuation corrections are included.
	Indeed, we will see that this generically yields a dynamical critical exponent between $2$ and $3$ for this theory.
	
	In total we can write the action for the dimensionally reduced theory as 
	\begin{align}\label{eq:bare_action_2+1d}
		S&[\bar{\psi},\psi,\bm{a}] \notag \\
		&= \frac{1}{2} \int \D x \int \D x' \, \bm{a}^{\mathsf{T}}(x) \left[ - \mathcal{D}_{0}^{-1}(x,x')\right] \bm{a}(x') \notag \\
		&\quad+ \int \D x \int \D x' \, \bm{\psi}^{\dagger}(x) \left[ - \mathcal{G}^{-1}[\bm{a}](x,x') \right] \bm{\psi}(x'),
	\end{align}
	where the four-component fermion fields $\bm{\psi} \coloneqq (\psi_{1}\,\psi_{2})^{\mathsf{T}}$ have propagator $\mathcal{G} \coloneqq \mathrm{diag}(\mathcal{G}_{1},\mathcal{G}_{2})$ given by
	\begin{align}
		-\mathcal{G}&_{\alpha}^{-1}[a_{\alpha}](x,x') = \Big[ (\partial_{\tau} - \mu) \bm{1} \notag \\
		&+ s_{\alpha} v_F \bm{\sigma} \cdot \left(\hat{\v{z}} \times \left\{ - \iu \bm{\nabla} + g \v{a}_{\alpha}^{\perp}(x) \right\}  \right) \Big] \delta(x-x'),
	\end{align}
	where $\v{a}_{\alpha}^{\perp}$ is defined to satisfy $\bm{\nabla} \cdot \v{a}_{\alpha}^{\perp} = 0$.
	In the momentum-space representation it is related to $a_{\alpha}(q)$ as $a_{\alpha}^{\perp i}(q) = a_{\alpha}(q)  \epsilon^{ij} q^j/\abs{\v{q}} $.
	
	\subsection{Gaussian-fluctuation action}\label{sec:gaussian_action}
	
\begin{figure}[b]
		\centering
		\includegraphics[width=\columnwidth]{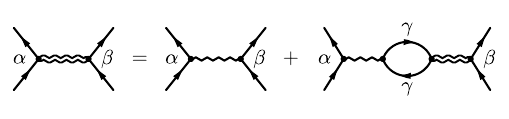}
		\caption{Diagrammatic representation of the Dyson equation for the propagator $\mathcal{D}_{\alpha\beta}$, illustrated with double wiggly lines.
		The fermion propagators $\mathcal{G}_{\alpha}$ are illustrated with plain lines while the bare propagator $\mathcal{D}_{0,\alpha\beta}$ is illustrated with the wiggly line. 
		The small circles denote the fermion-gauge field coupling.}
		\label{fig:dyson_eq}
	\end{figure}

	The Gaussian-fluctuation action is obtained by integrating out the spinon fields from the theory and expanding the resulting action to quadratic order in $\bm{a}$
	around the configuration with $\bm{a} = 0$.
	This yields
	\begin{align}
		S_{\mathrm{eff}}[\bm{a}] = - \tr\log\left(-\beta \mathcal{G}^{-1}_0 \right) + S_{\mathrm{G}}[\bm{a}],
	\end{align}
	where $\mathcal{G}_{0}$ denotes the fermion Green's function for $\bm{a}=0$ and the Gaussian-fluctuation part of the action is given by
	\begin{equation}
		S_{\mathrm{G}}[\bm{a}] =  \frac{1}{2} \int \D x \int \D x' \bm{a}^{\mathsf{T}}(x) \left[- \mathcal{D}^{-1}(x,x') \right] \bm{a}(x'),
	\end{equation}
	where the fluctuation propagator is
	\begin{widetext}
		\begin{equation}\label{eq:propagator_def}
			\left[- \mathcal{D}^{-1}(x,x') \right]_{\alpha\beta} = \left[- \mathcal{D}^{-1}_{0}(x,x') \right]_{\alpha\beta} - \frac{\delta^2}{\delta a_{\alpha}(x) \delta a_{\beta}(x')} \tr\log\left(-\beta \mathcal{G}^{-1}[\bm{a}]\right)\biggr\lvert_{\bm{a} = 0}.
		\end{equation}
		Resolving the functional trace in real space yields
		\begin{equation}\label{eq:inv_Dyson_eq}
			\left[\mathcal{D}^{-1}(x,x') \right]_{\alpha\beta} = \left[\mathcal{D}^{-1}_{0}(x,x') \right]_{\alpha\beta} - \delta_{\alpha\beta} \Pi_{\alpha}(x,x'),
		\end{equation}
		where
		\begin{equation}\label{eq:Pi_realspace_def}
			\Pi_{\alpha}(x,x') = g^2 \int \D y \int \D y' \tr\Big[ \mathcal{G}_{\alpha}(y,y') \gamma^{\perp}(y',x) \mathcal{G}_{\alpha}(y',y) \gamma^{\perp}(y,x') \Big],
	 	\end{equation}
 	\end{widetext}
	where $\gamma^{\perp}(y,x) = (\beta V)^{-1} \sum_{q} \e^{\iu q \cdot (y - x)} v_F \hat{\v{q}} \cdot \bm{\sigma}$ and $\hat{\v{q}} \coloneqq \v{q}/\abs{\v{q}}$.
	At this point it is clear that this procedure reproduces the random-phase approximation to the fluctuation propagator \cite{Lundemo-Sudbo-FluctuationConductivityUltraclean-2026b}.
	The Dyson equation implied by Eq.~\eqref{eq:propagator_def} for the gauge-field fluctuation propagator is illustrated diagrammatically in Fig.~\ref{fig:dyson_eq}.
	
	From now on we will assume that the chemical potentials on the two surfaces are equal, so that the particle-hole bubbles $\Pi_{\alpha}(p)$ are equal too and the $\alpha$ subscript can be omitted.
	Following Refs.~\cite{Witczak-Krempa-Kim-GaugefieldFluctuations3D-2010,Raghu-Zhang-CollectiveModesHelical-2010}, we now compute the particle-hole bubble by expressing the bare Green's functions in the helicity basis as
	\begin{equation}
		\mathcal{G}_{\alpha}(k) = \sum_{\eta = \pm 1} P_{\eta}(\v{k}) G_{\alpha\eta}(k),
	\end{equation}
	where 
	\begin{equation}
		P_{\eta}(\v{k}) = \frac{1}{2} \left[ \bm{1} + \eta \bm{\sigma} \cdot (\hat{\v{z}} \times \hat{\v{k}}) \right],
	\end{equation}
	and $G_{\alpha\eta}^{-1}(k) \equiv k_0 - \xi_{s_{\alpha}\eta}(\v{k}) = k_0 - s_{\alpha} \eta v_F \abs{\v{k}} + \mu$.
	The transverse particle-hole bubble is then given by
	\begin{align}\label{eq:Pi_momentumspace_def}
		\Pi(p) = \frac{g^2}{\beta V} \sum_{k \eta \eta'} &G_{\alpha\eta}(k) G_{\alpha \eta'}(k+p)f^{\eta\eta'}(\v{k},\v{k}+\v{p}),
	\end{align}
	where the form factor $f^{\eta\eta'}(\v{k},\v{k}+\v{p})$ is given by
	\begin{align}
		f^{\eta\eta'}(\v{k},\v{k}+&\v{p}) = \tr \left[ P_{\eta}(\v{k}) \gamma^{\perp}(-\v{p}) P_{\eta'}(\v{k}+\v{p}) \gamma^{\perp}(\v{p}) \right] \notag \\
		&= - \frac{v_F^2}{2} \left[ 1 - \eta \eta' \frac{k \cos(2\theta) + p \cos(\theta)}{\abs{\v{k}+\v{p}}} \right],
	\end{align}
	where $\theta$ is the angle between $\v{k}$ and $\v{p}$.
	
	The static uniform limit of the particle-hole bubble receives contributions from both intraband ($\eta = \eta'$) and interband ($\eta = -\eta'$) transitions, where the form factor is $f^{\eta,\eta}(\v{k},\v{k}) = - v_F^2 \sin^2(\theta)$ and $f^{\eta,-\eta}(\v{k},\v{k}) = - v_F^2 \cos^2(\theta)$ respectively.
	At zero temperatures we find $\Pi_{\mathrm{intra}}(0) = g^2 v_F^2 \nu(0)/2$ and $\Pi_{\mathrm{inter}}(0) = g^2 v_F^2 ( \Lambda - \abs{\mu}/v_F )/(4\pi v_F)$ where $\nu(0) = \abs{\mu}/(2\pi v_F^2)$ denotes the density of states at the Fermi level and $\Lambda$ is an ultraviolet momentum cutoff.
	Adding these contributions shows that the mass of the transverse gauge field is determined by $\Lambda$.
	To respect gauge invariance $\Pi(p)$ should therefore be regularized so that the transverse gauge field stays massless \cite{Witczak-Krempa-Kim-GaugefieldFluctuations3D-2010}.
	In contrast, no such freedom exist for the temporal component of the gauge field.
	Indeed, repeating the calculation for that case yields $\Pi_{00}(0) = - g^2 \nu(0)$.
	This shows that the temporal gauge-field fluctuations are gapped at finite chemical potential and can therefore be omitted in the long-wavelength effective theory as argued earlier \cite{Witczak-Krempa-Kim-GaugefieldFluctuations3D-2010}.
	
	In the long-wavelength limit the dynamical part of the transverse particle-hole bubble is dominated by the intraband transitions.
	Up to corrections of order $(p/k_F)^2$ we can approximate the form factor as its uniform value.
	Continuing to real frequencies and subtracting the static uniform limit we find
	\begin{align}
		\begin{split}
			\Pi_{\mathrm{intra}}(\omega,\v{p}) &\approx g^2 v_F^2 \nu(0) \left( \frac{\omega^{+}}{v_F p} \right) \\
			&\quad \times \int_{0}^{2\pi} \frac{\D \theta}{2\pi} \frac{\sin^2(\theta)}{\cos(\theta)- \omega^{+}/(v_F p)}
		\end{split} \\
        &= g^2 v_F^2 \nu(0) s \left[ \sqrt{s^2 - 1} - s \right],
	\end{align}
	where $\omega^{+} \coloneqq \omega + \iu 0$ and $s\coloneqq \omega^{+}/(v_F p)$.
	Inside the particle-hole continuum $\omega < v_F p$ the leading term is the familiar Landau damping, i.e., $\Pi(\omega, \v{p} ) \approx \iu \gamma \omega/p$, where $\gamma \coloneqq g^2 \nu(0) v_F$.

	\section{Thermal response}\label{sec:thermal_response}
	
	A linear response theory for thermal transport was developed in the seminal work by Luttinger in 1964 \cite{Luttinger-Luttinger-TheoryThermalTransport-1964}.
	The approach consisted in coupling the many-body system to an external ``gravitational potential" conjugate to the energy density and subsequently computing its linear response.
	A rationale for this can be made from the observation that the energy density is given by the $00$ component of the energy-momentum tensor $\rho_{E} = T^{00}$ which in a relativistic system is related to the matter action $S$ as
	\begin{equation}\label{eq:stress_tensor}
		T^{\mu\nu} = \frac{2}{\sqrt{g}}\frac{\delta S}{\delta g_{\mu\nu}},
	\end{equation}
	where $g$ is shorthand for the determinant of the spacetime metric $g_{\mu\nu}$ \cite{Gromov-Abanov-ThermalHallEffect-2015}.
	The thermal linear response theory of Luttinger can therefore be extended to include the vector part of the external source by considering the response of the many-body system to a variation in the spacetime metric $\h_{\mu 0} \equiv \h_{\mu}$.
	The external field $\h_{\mu}(x)$ now takes the role of the external gauge field $A_{\mu}(x)$ of electromagnetic linear response theory. 
	The advantage of this extended formulation is that it eases the verification of the continuity equation $\partial_{\mu} T^{\mu 0} = 0$, corresponding to the conservation of energy.
	In a translationally invariant system, establishing this conservation law is equivalent to establishing gauge invariance of the effective action of the $\h_{\mu}$ field  \cite{Altland-Simons-CondensedMatterField-2023}
	\begin{equation}\label{eq:S_eff_h}
		S_{\mathrm{eff}}[\h] = \frac{1}{2} \int \D x \int \D x' \h_{\mu}(x) K^{\mu\nu}(x,x') \h_{\nu}(x') + \dots,
	\end{equation}
	whose derivation will be the subject of this section.
	Indeed, a demonstration of the relevant conservation law is required for any meaningful calculation of a transport property \cite{He-Levin-EstablishingConservationLaws-2014}.
	
	To be able to describe the thermal drag we will introduce independent external fields $\h_{\mu}^{\alpha}$ for each surface $\alpha$.
	The response kernel $K^{\mu\nu}_{\alpha\beta}$ is therefore a matrix relating a heat current on surface $\alpha$ to a temperature gradient on surface $\beta$, i.e.,
	\begin{equation}\label{eq:current_realspace}
		J^{\mu}_{\alpha}(x) = \int \D x' \sum_{\beta} K^{\mu\nu}_{\alpha\beta}(x,x') \h_{\nu}^{\beta}(x').
	\end{equation}
	The corresponding thermal conductivity tensor is related to the response kernel as
	\begin{equation}\label{eq:kappa_def_kubo}
		\kappa^{ij}_{\alpha\beta}(\omega,T) = \frac{1}{T} \frac{\iu}{\omega + \iu0} K^{ij}_{\alpha\beta}(\omega+\iu0,\v{0}).
	\end{equation}
	
	Since we are dealing with a non-relativistic system, the definition in Eq.~\eqref{eq:stress_tensor} cannot be used directly to compute the energy-momentum tensor.
	For the local part of the action one can employ the canonical definition that derives from the Noether current of time- and space translation symmetry \cite{He-Levin-EstablishingConservationLaws-2014}
	\begin{equation}\label{eq:Tmunu}
		T^{\mu\nu} = \mathcal{L} \mathfrak{\g}^{\mu\nu} - \sum_{a} \frac{\partial \mathcal{L}}{\partial \partial_{\mu} \phi_{a}} \partial^{\nu}\phi_{a},
	\end{equation}
	where $\mathcal{L}$ is the Euclidean Lagrangian, $\g \coloneqq \mathrm{diag}(1,-1,-1)$ is the Minkowski metric and $(\phi_{a})$ is the set of fields in the theory.
	For the non-local part, notably the bare gauge-field action and the fermion-gauge field coupling, this definition is not useful.
	However, these terms give rise to a coupling to the external source field $\bm{\h}$ that can be acquired by using a minimal substitution of the form $\v{p}\mapsto \v{p}+ \bm{\h} \partial_{\tau}$ \cite{Tatara-Tatara-ThermalVectorPotential-2015,Saleem-Saleem-KeldyshTheoryThermal-2024}.
	This approach moreover allows deriving the ``diamagnetic" part of the thermal currents needed to establish the conservation law.
	Such terms do not follow directly from a calculation of $T^{\mu\nu}$.

	\subsection{Fluctuation response kernel}\label{sec:response_kernel}
	
		\begin{figure*}[t]
		\centering
		\includegraphics[width=\textwidth]{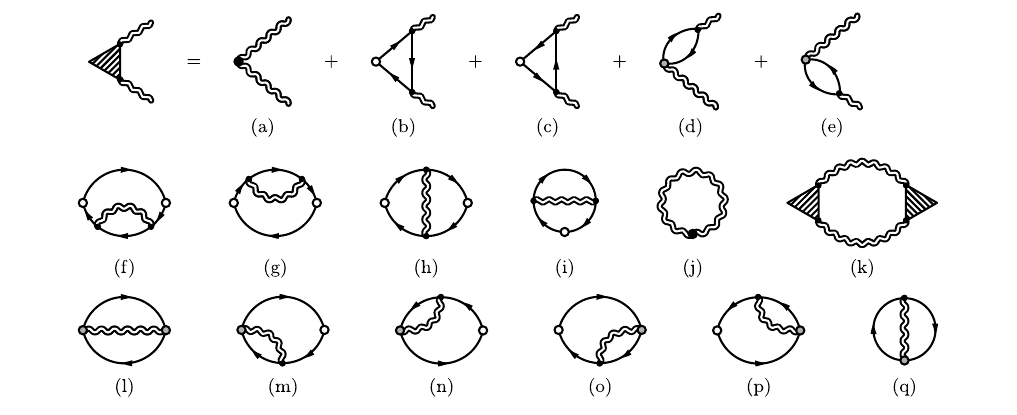}
		\caption{Gaussian-fluctuation diagrams contributing to the heat current. 
			The external vertex coupling the spinons $\psi$ to $\h_{\mu}$ is denoted as an open circle, the one coupling the gauge field $\bm{a}$ and $\h_{\mu}$ is denoted as a black circle and the vertex that derives from the interaction between the spinons $\psi$ and the gauge field $\bm{a}$ is denoted as a grey circle.
			Diagram (a) shows the bare bosonic vertex, (b) and (c) are the standard AL vertices while (d) and (e) are the mixed vertices.
			Diagrams (f) and (g) are SE diagrams, (h) is the MT diagram while (i) and (j) are  two ``diamagnetic" diagrams.
			Diagram (k) is the bosonic bubble that has the structure of an AL diagram.
			Lastly, diagram (l) is the $B$ diagram, (m) and (n) are the $L$ diagrams, (o) and (p) are the $R$ diagrams and (q) is the $O$ diagram.
		}
		\label{fig:diagrams}
	\end{figure*}
	
	The effective action approximated at the Gaussian-fluctuation level in the presence of the external field $\h$ is given by
	\begin{align}\label{eq:S_eff_h_exact}
		S_{\mathrm{eff}}[\h] &= -\log \int \DD [\bm{a}] \, \e^{- S_{\mathrm{G}}[\bm{a},\h] + \tr\log\left( -\beta \mathcal{G}_0^{-1}[\h] \right) } \notag \\
		= \frac{1}{2}&\tr\log\left( -\beta \mathcal{D}^{-1}[\h] \right)-\tr\log\left( -\beta \mathcal{G}_0^{-1}[\h] \right),
	\end{align}
	where $\mathcal{D}[\h]$ denotes the Gaussian-fluctuation propagator in the presence of the external $\h$ field.
	In passing to Eq.~\eqref{eq:S_eff_h_exact} we have neglected the fact that coupling to $\h$ shifts the saddle point of $\bm{a}$, producing additional diagrams from the implicit $\h$ dependence of the saddle point itself \cite{Boyack-Lopes-ElectromagneticResponseSuperconductors-2020}.
	This is permitted since our treatment involves linearising the spinon dispersion at the Fermi level, giving rise to an emergent particle-hole symmetry under which these additional corrections vanish.       
	The heat current response function $K^{\mu\nu}$ appearing in Eqs.~\eqref{eq:S_eff_h} and \eqref{eq:current_realspace} is found by performing two functional derivatives of the effective action in Eq.~\eqref{eq:S_eff_h_exact} with respect to $\h$.
	The fluctuation contribution to the response kernel is determined by the first term of Eq.~\eqref{eq:S_eff_h_exact} and is given by
	\begin{subequations}\label{eq:K_def}
		\begin{align}
			&K_{\mathrm{fluc}}^{\mu\nu,\alpha\beta}(x,x') \notag \\
			&\quad = - \frac{1}{2} \int \prod_{i=1}^{4} \D z_i \tr \Big[ \mathcal{D}(z_1,z_2) \Lambda^{\mu}_{\alpha}(z_2,z_3;x) \notag \\
			&\hspace{8.4em}\times \mathcal{D}(z_3,z_4) \Lambda^{\nu}_{\beta}(z_4,z_1;x') \Big] \\
			&\quad+ \frac{1}{2} \int \prod_{i=1}^{2} \D z_i \tr \Big[ \mathcal{D}(z_1,z_2) \Xi^{\mu\nu}_{\alpha\beta}(z_2,z_1;x,x') \Big],
		\end{align}
	\end{subequations}
	where the effective vertices are given by
	\begin{subequations}\label{eq:vertices_def}
		\begin{align}
			\Lambda^{\mu}_{\alpha}(z_1,z_2;x) &\coloneqq \frac{\delta \mathcal{D}^{-1}[\h](z_1,z_2)}{\delta \h_{\mu}^{\alpha}(x)} \biggr\lvert_{\h=0} \label{eq:Lambda_def}\\
			\Xi^{\mu\nu}_{\alpha\beta}(z_1,z_2;x,x') &\coloneqq \frac{\delta^2 \mathcal{D}^{-1}[\h](z_1,z_2)}{\delta \h_{\mu}^{\alpha}(x) \delta \h_{\nu}^{\beta}(x')} \biggr\lvert_{\h=0}. \label{eq:Xi_def}
		\end{align}
	\end{subequations}
	The remaining trace in Eq.~\eqref{eq:K_def} is over the $2\times 2$ matrix grading of the fluctuation propagator generated by the two surfaces $\alpha=1,2$.   
	Note that while the fluctuation correction to $\mathcal{D}^{-1}$ in Eq.~\eqref{eq:inv_Dyson_eq} is diagonal in this basis, the bare part is not, meaning that the full propagator generically has off-diagonal elements.
	
	An important difference between the fluctuation theory of heat transport and that of charge transport is that both the bare part of the fluctuation propagator and the interactions invariably contribute to the response kernel. 
	This can be seen by the fact that every term in the Euclidean Lagrangian generically contributes to $T^{\mu0}$ in Eq.~\eqref{eq:stress_tensor}.
	The consequence of this is that the well-known Gaussian-level set of fluctuation diagrams consisting of the self-energy (SE), Maki-Thompson (MT) and Aslamazov-Larkin (AL) diagrams is extended by additional diagrams.
	These are shown in Fig.~\ref{fig:diagrams}.
	Whenever the bare fluctuation propagator and the Yukawa-like coupling between the fluctuating boson and the fermions are non-local, these diagrams also contribute to $T^{j0}$ and hence, the thermal conductivity.
	The diagrams shown in Fig.~\ref{fig:diagrams} are therefore the generic set of Gaussian-fluctuation diagrams for thermal transport. 
	
	In the diagrams there are three different external vertices, drawn as filled, open and grey circles. 
	These correspond to the bare vertex for the gauge field $\Lambda_{0}^{\mu}(p,p-q)$, the bare vertex for the spinons $\gamma^{\mu}(k,k-q)$ and the vertex deriving from the interaction between the gauge field and the spinons $\gamma_{\perp}^{\mu}(p,p-q)$.
	The latter gives rise to the new AL vertices in Fig.~\ref{fig:diagrams} (d) and (e), which we refer to as ``mixed vertices", as well as the anomalous bubble diagrams in Fig.~\ref{fig:diagrams} (l)-(q).
	The complete expressions for these diagrams are shown in Appendix.~\ref{app:diagrams}.
	
	\subsection{Ward identity}\label{sec:ward}
	
	The implementation of the conservation law for the energy current into the many-body linear response theory is more subtle than it is for electrical current \cite{He-Levin-EstablishingConservationLaws-2014}.
	Whereas electromagnetic linear response derives from gauging an internal symmetry, thermal linear response requires gauging the time-translational symmetry itself.  
	As a consequence one may expect a general time-dependent gauge field $\h_{\mu}(x)$ to spoil the very symmetry from which it originated. 
	Indeed, only the static time reparametrizations form a true global $\mathrm{U}(1)$ group \cite{Saleem-Saleem-KeldyshTheoryThermal-2024}.
	Nevertheless, for a general time-dependent $\h_{\mu}(x)$ the Ward identity corresponding to the conservation law for energy only picks up a contact term given by the equilibrium energy current \cite{Kovtun-Kovtun-LecturesHydrodynamicFluctuations-2012,Herzog-Herzog-LecturesHolographicSuperfluidity-2009}.
	These contact terms vanish and the Ward identity for the total energy current $\sum_{\alpha} J_{\alpha}^{\mu}(q)$ due to a thermal gradient only on surface $\beta$ takes the form
	\begin{equation}\label{eq:Ward}
		q_{\mu} \sum_{\alpha} K^{\mu\nu}_{\alpha\beta}(q) = 0.
	\end{equation}
	Here we note that the sum over $\alpha$ has to include the bulk, $b$, in addition to the two surfaces.
	This is to account for the heat-current contributions from the bare part of the fluctuation propagator which represents the bulk propagation of the gauge-field, and thus must be coupled to a separate source $\h_{\mu}^{b}$.

	In Appendix~\ref{app:diagrams} we derive the expressions for the bare vertices $\gamma^{\mu}(k-q,k)$, $\gamma_{\perp}^{\mu}(p-q,p)$ and $\Lambda_{0}^{\mu}(p-q,p)$ and show that they satisfy the bare Ward identities given by
	%\begin{subequations}
		\begin{align}
			&q_{\mu} \gamma^{\mu}_{\alpha}(k-q,k) = (k_0-q_0) \mathcal{G}^{-1}_{0\alpha}(k) - k_0 \mathcal{G}^{-1}_{0\alpha}(k-q), \\
			&q_{\mu} \gamma^{\mu}_{\perp\alpha}(p-q,p) = p_0 \gamma^{\perp}_{\alpha}(p-q) - (p_0-q_0) \gamma^{\perp}_{\alpha}(p), \\
			\intertext{and}
			&q_{\mu} \Lambda^{\mu}_{0}(p-q,p) = p_0 \mathcal{D}_{0}^{-1}(p-q) - (p_0-q_0) \mathcal{D}_{0}^{-1}(p).
		\end{align}
	%\end{subequations}
	Note the opposite sign in the first compared to the last two; this derives from the fact that $\gamma^{\mu}(x,y;z) \coloneqq - \delta \mathcal{G}^{-1}[\h](x,y)/\delta \h_{\mu}(z)$, while $\Lambda_{0}^{\mu}$ is defined according to Eq.~\eqref{eq:Lambda_def} and $\gamma_{\perp}^{\mu}[\h](y_1,y_2;x,z) \coloneqq \delta \gamma^{\perp}(y_1,y_2;z)/\delta \h_{\mu}(x)$.
	In addition there are vertices $\Gamma^{\mu\nu}(p,q,q')$, $\Gamma_{\perp}^{\mu\nu}(p,q,q')$ and $\Gamma_{0}^{\mu\nu}(p,q,q')$ corresponding to diamagnetic-like couplings to the external gauge field, that give rise to the diagrams in Figs.~\ref{fig:diagrams} (i), (j) and (q).
	A somewhat lengthy but straightforward application of the contractions of these bare vertices shows that the set of diagrams in Fig.~\ref{fig:diagrams} corresponds to a conserving approximation for the heat current, in the sense that Eq.~\eqref{eq:Ward} is satisfied.
	This is shown in Appendix~\ref{app:ward}.
	
	\section{Thermal drag resistivity}\label{sec:thermal_drag}
	
	The thermal drag current is the heat current $J^{\mu}_{\alpha}$ on surface $\alpha$ due to a temperature gradient on surface $\beta \neq \alpha$.
	This is determined by the off-diagonal element $\kappa_{12}$.
	%On the other hand, the thermal drag resistivity $\rho_{D}(\omega)$ is determined by the off-diagonal elements of the inverted matrix $\kappa^{-1}$.
	By expressing the thermal conductivity matrix in terms of the bare (Drude) parts and the fluctuation corrections as $\kappa = \kappa^{(0)} + \delta \kappa$, we can invert $\kappa$ to leading order in the fluctuation corrections and obtain the \textit{thermal drag resistivity} as 
	\begin{equation}\label{eq:rho_D_def}
		\rho_{D}(\omega) \coloneqq -\rho_{12}(\omega) = \frac{\delta \kappa_{12}(\omega)}{\kappa_{11}^{(0)}(\omega) \kappa_{22}^{(0)}(\omega)},
	\end{equation}
    where the sign is chosen according to the convention used in Coulomb drag \cite{Narozhny-Levchenko-CoulombDrag-2016}.
	To leading order in the fluctuations, we must also determine the bare conductivities.
	By performing the two functional derivatives with respect to $\bm{\h}$ of the second term in Eq.~\eqref{eq:S_eff_h_exact} one finds the standard Kubo formula for the thermal conductivity, which can be computed to yield
	\begin{equation}\label{eq:kappa_bare}
		\kappa_{\alpha\alpha}^{(0)} = v_F^2 \nu_{\alpha}(0) T  \frac{\pi^2}{12} \frac{\iu}{\omega+\iu0} = C \abs{\mu} T \frac{\iu}{\omega+\iu0} ,
	\end{equation}  
	where $C=\pi/24$ is a numerical prefactor.
	In the last transition we have invoked that the chemical potentials of the top and bottom surface are equal.

	\begin{figure}[htb]
		\centering
		\includegraphics[width=\columnwidth]{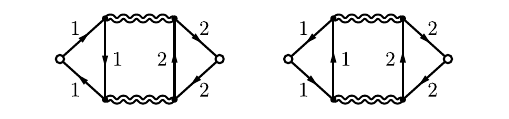}
		\caption{The two AL diagrams that contribute to the thermal drag. The labels next to the fermion lines indicate which surface they reside on.}
		\label{fig:drag_diagrams}
	\end{figure}
	
	Being concerned with the DC limit of the thermal drag resistivity we can focus on the part of $\delta \kappa_{12}$ that goes like $\sim 1/\omega^2$.
	As we will demonstrate shortly, this part comes only from the AL diagrams shown in Fig.~\ref{fig:drag_diagrams}, similar to those appearing in Coulomb drag \cite{Narozhny-Levchenko-CoulombDrag-2016}.
	The drag diagrams are determined by the fluctuation kernel given by
	\begin{equation}\label{eq:K_drag}
		\begin{split}
			K_{12}^{jj}(q_0,\v{0}) = - \frac{1}{2\beta V} \sum_{p} &\Lambda^{j}_{1}(p-q_0,p) \mathcal{D}_{12}(p) \\
			\times&\Lambda^{j}_{2}(p,p-q_0) \mathcal{D}_{21}(p-q_0), 
		\end{split}
	\end{equation}
	where $\Lambda^{\mu}_{\alpha}(p,p-q_0)$ here refers to the sum of diagrams (b) and (c) in Fig.~\ref{fig:diagrams} for fermions at surface $\alpha$ and $\mathcal{D}_{12}(p)$ is the off-diagonal part of the fluctuation propagator, which is given by
	\begin{align}\label{eq:D_12}
		\begin{split}
			\mathcal{D}_{12}&(p) = \frac{-1}{\chi_0 \abs{\v{p}}} \frac{1}{\sinh(L_z \abs{\v{p}})} \\
			&\times \frac{1}{1 + \alpha^2 \abs{p_0}^2/\v{p}^4 + 2 \alpha \abs{p_0}/\v{p}^2 \coth(L_z \abs{\v{p}}) },
		\end{split}
	\end{align}
	where $\chi_0 \coloneqq v^2/g_0^2$ and $\alpha \coloneqq \gamma/\chi_0$, where $\gamma$ is the Landau damping parameter.
	Moreover, $p-q_0$ here is to be understood as $(p_0-q_0,\v{p})$.	 
	
	\begin{widetext}
	\subsection{Long-wavelength limit of AL triangle block}
	
	Without loss of generality, we can choose $\mu > 0$ so that the bands crossing the Fermi level are characterized by $s_{\alpha} \eta = +$.
	We simplify the AL vertices by projecting onto the occupied bands.
	For $\alpha = 1$ this yields
	\begin{subequations}\label{eq:AL_vertex_zero_momentum}
		\begin{align}
			\Lambda_{1}^{j}(p,p-q_0) &\approx \frac{g^2}{\beta V} \sum_{k} G_{+}(k) G_{+}(k-q_0) G_{+}(k+p-q_0)\left( k_{0} - \frac{q_0}{2}\right) f^{j}_{\Lambda}(\v{k},\v{k}+\v{p}) \\
			&+\frac{g^2}{\beta V} \sum_{k} G_{+}(k-p) G_{+}(k-q_0) G_{+}(k) \left( k_{0} - \frac{q_0}{2}\right) f^{j}_{\Lambda}(\v{k},\v{k}-\v{p}),
		\end{align}
	\end{subequations}
	where the form factor is given by
	\begin{equation}
		\begin{split}
			f^{j}_{\Lambda}(\v{k},\v{k}+\v{p}) = &\tr \Big[ P_{+}(\v{k}) v^{j} P_{+}(\v{k})\gamma^{\perp}(-\v{p}) P_{+}(\v{k}+\v{p}) \gamma^{\perp}(\v{p}) \Big],
		\end{split}
	\end{equation}
	and the velocity operator is $v^{j} \coloneqq v_F\epsilon^{jk} \sigma_k$.
	Now note that $P_{+}(\v{k}) v^{j} P_{+}(\v{k}) = \hat{v}^{j}(\v{k}) P_{+}(\v{k})$, where $\hat{v}^{j}(\v{k}) \coloneqq \partial \epsilon_{+}(\v{k})/\partial k_j = v_F \hat{k}^{j}$.
	This implies we can reduce the form factor as $f_{\Lambda}^{j}(\v{k},\v{k}+\v{p}) = \hat{v}^{j}(\v{k}) f(\v{k},\v{k}+\v{p}) $, where $f$ denotes the intraband form factor of the particle-hole bubble.
	
	To simplify the product of the three remaining Green's functions in the AL vertex, we employ the following identity
	\begin{equation}
		k_0 - \frac{q_0}{2} = \frac{1}{2}\left[ G_{+}^{-1}(k) + G_{+}^{-1}(k-q_0) \right] + \xi_{+}(\v{k}).
	\end{equation}
	Inserting this into Eq.~\eqref{eq:AL_vertex_zero_momentum} yields
	\begin{align}
		\Lambda^{j}_{1}(p,p-q_0) \approx \left[ \Upsilon^{j}(p) + \Upsilon^{j}(p-q_0) \right] -\frac{1}{q_0} \left[ \Upsilon^{j}_{\xi}(p) - \Upsilon^{j}_{\xi}(p-q_0) \right],
	\end{align}
	where

		\begin{equation}\label{eq:Upsilon_def}
			\Upsilon^{j}(p) \coloneqq \frac{g^2}{\beta V} \sum_{k} \frac{1}{2} \left( \hat{v}^{j}(\v{k}) + \hat{v}^{j}(\v{k}+\v{p}) \right) f(\v{k},\v{k}+\v{p}) G_{+}(k) G_{+}(k+p),
		\end{equation}
		and
		\begin{equation}
			\Upsilon^{j}_{\xi}(p) \coloneqq \frac{g^2}{\beta V} \sum_{k} \left( \hat{v}^{j}(\v{k}+\v{p}) \xi_{+}(\v{k}+\v{p}) - \hat{v}^{j}(\v{k}) \xi_{+}(\v{k}) \right) f(\v{k},\v{k}+\v{p}) G_{+}(k) G_{+}(k+p).
		\end{equation}
		The correlation function $\Upsilon^{j}(p)$ in the first term corresponds to a particle-hole bubble with an insertion of the average velocity at $\v{k}+\v{p}$ and $\v{k}$. 
		The last term is further simplified using 
		\begin{align}
			\left( \hat{v}^{j}(\v{k}+\v{p}) \xi_{+}(\v{k}+\v{p}) - \hat{v}^{j}(\v{k}) \xi_{+}(\v{k}) \right) &= \frac{1}{2} \left( \hat{v}^{j}(\v{k}) + \hat{v}^{j}(\v{k}+\v{p}) \right) \left( \xi_{+}(\v{k}+\v{p}) - \xi_{+}(\v{k}) \right) \notag \\
			&+ \frac{1}{2} \left( \xi_{+}(\v{k}) + \xi_{+}(\v{k}+\v{p}) \right) \left( \hat{v}^{j}(\v{k}+\v{p}) - \hat{v}^{j}(\v{k}) \right).
		\end{align}
		Moreover, using the identity \cite{Lundemo-Sudbo-DivergentSpinConductivity-2026}
		\begin{equation}\label{eq:diff_energy_identity}
			\xi(\v{k}+\v{p}) - \xi(\v{k}) = p_0 - \left[ G_{+}^{-1}(k+p) - G_{+}^{-1}(k) \right],
		\end{equation}  
		we find that
		\begin{equation}
			\Lambda^{j}_{1}(p,p-q_0) \approx - \frac{1}{q_0} \left[ (p_0-q_0) \Upsilon^{j}(p) - p_0 \Upsilon^{j}(p-q_0) \right] - \frac{1}{q_0} \left[ \Upsilon^{j}_{\bar{\xi}\Delta v}(p) - \Upsilon^{j}_{\bar{\xi}\Delta v}(p-q_0) \right],
		\end{equation}
		where we have defined
		\begin{equation}\label{eq:Upsilon_barxiDeltav}
			\Upsilon^{j}_{\bar{\xi}\Delta v}(p) \coloneqq \frac{g^2}{\beta V} \sum_{k} \frac{1}{2} \left( \xi_{+}(\v{k}) + \xi_{+}(\v{k}+\v{p}) \right) \left( \hat{v}^{j}(\v{k}+\v{p}) - \hat{v}^{j}(\v{k}) \right) f(\v{k},\v{k}+\v{p}) G_{+}(k) G_{+}(k+p).
		\end{equation}
		Hence, the second part contains a particle-hole bubble with an insertion of the average energy as well as the relative velocity at $\v{k}+\v{p}$ and $\v{k}$. 
 	\end{widetext}
 	The resulting functions $\Upsilon^{j}(p)$ and $\Upsilon^{j}_{\bar{\xi}\Delta v}(p)$ can be computed by contracting with $\v{p}$.
 	Denoting the average velocity appearing in Eq.~\eqref{eq:Upsilon_def} as $\bar{\v{v}}$ we find that
 	\begin{align}
 		\v{p}\cdot \bar{\v{v}} &= \frac{v_F}{2} \left[ \v{p}\cdot \frac{\v{k}}{\abs{\v{k}}} + \v{p} \cdot \frac{\v{k}+\v{p}}{\abs{\v{k}+\v{p}}}\right] \notag \\
        &\approx v_F p \left[ \cos(\theta) + \frac{p}{2 k} \left(1-\cos^{2}(\theta)\right) \right] ,
 	\end{align}
 	up to corrections of order $(p/k_F)^2$.
 	Using Eq.~\eqref{eq:diff_energy_identity} again yields 
 	\begin{equation}
 		\Upsilon^{j}(p) \approx \frac{p^{j}}{\abs{\v{p}}^2} p_0 \Pi(p),
 	\end{equation}
 	in the long-wavelength limit.
 	Repeating the same calculation for the bottom surface with opposite helicity yields the same result.
 	We note that for a single quadratic band the particle-hole bubble with an average-velocity insertion, these simplifications are exact \cite{Lundemo-Sudbo-DivergentSpinConductivity-2026}.
 	Here they apply in the long-wavelength limit.
 	Under the same approximations, the second part of the AL vertex that derives from Eq.~\eqref{eq:Upsilon_barxiDeltav} is suppressed relative to the one coming from $\Upsilon^{j}(p)$.
 	In total, we conclude that
 	\begin{equation}\label{eq:AL_simplification}
 		\Lambda_{\alpha}^{j}(p,p-q_0) \approx \frac{p^{j}}{\abs{\v{p}}^2} \frac{p_0 (p_0-q_0)}{q_0} \left[ \Pi(p-q_0) - \Pi(p) \right].
 	\end{equation}
 	
 	\subsection{Contour integral}
 	
 	The remaining bosonic Matsubara summation in Eq.~\eqref{eq:K_drag} is converted to a contour integral in the standard fashion, using that ($q_0 = \iu \Omega_m$)
 	\begin{equation}
 		\begin{split}
 			T \sum_{n\in\ZZ} &F(\iu\Omega_n, \iu\Omega_n-\iu\Omega_m) \\
 			&= \frac{1}{4\pi \iu} \oint_{C} \D z  \coth\left(\frac{z}{2 T}\right) F(z,z-\iu\Omega_m),
 		\end{split}
 	\end{equation}
 	where $C$ denotes the contour enclosing all the bosonic Matsubara frequencies and avoiding the branch cuts at $\Im(z)=0$ and $\Im(z) = \Omega_m$.
 	The integrand $F$ is given by
 	\begin{equation}
 		F(z,z') = - \Lambda^{j}_{1}(z',z) \mathcal{D}_{12}(z) \Lambda^{j}_{2}(z,z') \mathcal{D}_{21}(z'),
 	\end{equation}
 	where we have suppressed the dependence on the spatial momentum $\v{p}$.
 	The cuts at $\mathrm{Im}(z)=0$ and $\Im(z)= \Omega_m$ derive from the non-analyticity of the particle-hole bubble that sits both in the propagators as well as the vertices.
 	
\begin{figure}[htb]
		\centering
		\includegraphics[width=\columnwidth]{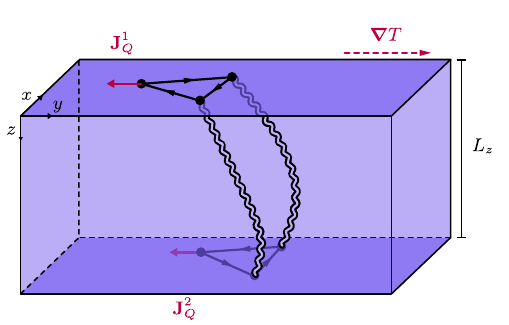}
		\caption{Schematic illustration of the Aslamazov-Larkin process giving rise to the thermal drag in the TMI, relating a current $\v{J}_{Q}^{2}$ on one surface due to a temperature gradient $\bm{\nabla}T$ in the other.}
		\label{fig:drag_schematic}
	\end{figure}

 	When computing the DC limit of Eq.~\eqref{eq:rho_D_def} we need to extract the part of the interlayer conductivity that goes like $\sim1/\omega^2$ after performing the analytical continuation $\iu\Omega_m\to \omega + \iu 0$.
 	This is determined by the integral over the part of the contour lying between the branch cuts \cite{Kamenev-Oreg-CoulombDragNormal-1995}, involving the function $F(z+\iu0,z'-\iu0) \equiv F^{RA}(z,z')$.
 	For this we need the AL vertex in Eq.~\eqref{eq:AL_simplification} evaluated across the cut in the DC limit, i.e., 
 	\begin{align}
 		\lim_{\omega\to0} \omega \Lambda^{j}_{RA}(z,z-\omega) = - 2\iu z^2 \frac{p^j}{\abs{\v{p}}^2} \Im \Pi^{R}(z,\v{p}),
 	\end{align}
 	where the factor of $\omega$ on the left-hand side is included to compensate the $1/\omega$ behavior of the vertex.
 	Note that the absence of such a $1/\omega$ behavior is the reason why the diagrams in Figs.~\ref{fig:diagrams} (a), (d) and (e) do not contribute to the DC thermal drag resistivity. 
 	Combining this with Eqs.~\eqref{eq:kappa_def_kubo}, \eqref{eq:rho_D_def} and \eqref{eq:kappa_bare}, we finally find that the real part of the DC thermal drag resistivity is given by
 	\begin{equation}
 		\begin{split}
 			\rho_D &= \frac{1}{2 C^2 \mu^2} \frac{1}{T^4} \int \frac{\D^2 p}{(2\pi)^2} \frac{p^j p^j}{\abs{\v{p}}^4}  \\
 			\times &\int \frac{\D z}{2\pi} \frac{z^4}{\sinh^2(z/2T)} \abs{\mathcal{D}_{12}^{R}(z,\v{p})}^2 \left( \Im \Pi^{R}(z,\v{p}) \right)^2,
 		\end{split}
 	\end{equation}
 	where we have used that $\mathcal{D}^{R}(z) \mathcal{D}^{A}(z) = \abs{\mathcal{D}^{R}(z)}^2$, and no summation over $j$ is implied on the right-hand side.
 	A schematic illustration of the physical process giving rise to the thermal drag is shown in Fig.~\ref{fig:drag_schematic}.
 	
 	\subsection{Scaling function}
 	
\begin{figure*}[t]
		\begin{minipage}{0.49\textwidth}
			\centering
			\includegraphics[width=\columnwidth]{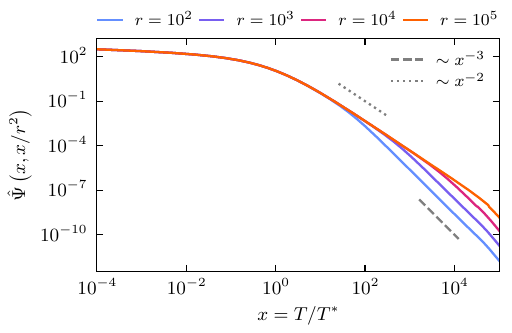}
			\caption{Scaling function $\Psi(x,x/r^2)/\Psi_0$ as a function of $x$ for a range of values of $r = T''/T^*$ in logarithmic axes. The asymptotic scaling behaviors for intermediate and large temperatures are also included as dotted and dashed lines respectively. }
			\label{fig:Psi_x}
		\end{minipage}
		~
		\begin{minipage}{0.49\textwidth}
			\centering
			\includegraphics[width=\columnwidth]{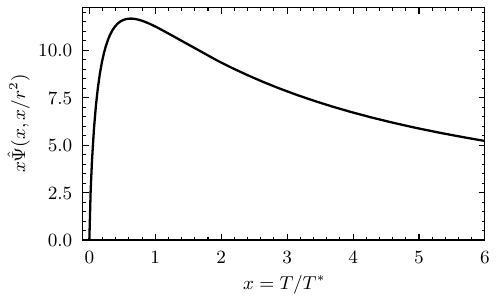}
			\caption{Temperature dependence of $\rho_{D}(T) \propto x \Psi(x,x/r^2)$ for $r=10^{4}$. 
            Notice that the maximum of the function $x\Psi(x,x/r^2)$ lies at roughly $x\approx 1$, as explained in the text.
            }
			\label{fig:rho_D_nonlog}
		\end{minipage}
	\end{figure*}

 	After introducing dimensionless variables $\nu\coloneqq z/T$ and $\rho \coloneqq p/\sqrt{\alpha T}$ we can express the resistivity as a scaling function of two dimensionless temperature scales 
 	\begin{equation}
 		\rho_{D}(T) = \frac{T}{\mu^2} \Psi\left( \frac{T}{T^*}, \frac{T}{T'} \right),
 	\end{equation}
 	where $T^{*} \coloneqq 1/(L_z^2 \alpha)$ and $T' \coloneqq \alpha v_F^2$. 
 	The scaling function $\Psi(x,y)$ is given by
 	\begin{align}
 		\Psi(x,y) = 2 &\Psi_{0} \int_{0}^{\infty} \frac{\D \rho}{\rho^5} \int_{0}^{\rho/\sqrt{y}} \D \nu \frac{\nu^6}{\sinh^2(\nu/2)} \frac{1}{\sinh^2(\sqrt{x} \rho)} \notag \\
 		&\times  \frac{1}{(1 - \nu^2/\rho^4)^2 + 4 \nu^2/\rho^4 \coth^2(\sqrt{x}\rho)},
 	\end{align}
 	where $\Psi_{0} \coloneqq \pi/(2 C^2 (2\pi)^3)$ is a numerical prefactor.
	The first crossover temperature $T^{*}$ derives from the thickness dependence of the fluctuation propagator, while the second, $T'$, comes from the upper limit of the intraband particle-hole continuum.
	These temperatures can be used to define a third temperature scale that is independent of the interaction strength $T'' \coloneqq \sqrt{T^{*} T'} = v_F/L_z$. 
	In Fig.~\ref{fig:Psi_x} we plot the function $\Psi(x,x/r^2)$ for fixed ratios $r \coloneqq T''/T^{*}$.
	
	In Fig.~\ref{fig:Psi_x} we see that a large value of $r$ opens up an intermediate scaling regime where the function $\Psi(x,x/r^2)$ goes like $\sim 1/x^2$.
	This connects a low-temperature regime where $\Psi(x,x/r^2) \sim \log(1/x)$ and a high-temperature regime where $\Psi(x,x/r^2) \sim 1/x^3$.
    The low-temperature behavior is derived in Appendix~\ref{app:asymptotic_integral}.
	Inserting the expression for $\alpha$ we find that 
	\begin{equation}
		r = \frac{T''}{T^{*}} = \frac{(g_0 g)^2}{v} \frac{v_F }{v} \frac{L_z}{\lambda_F},
	\end{equation}
	where $\lambda_F$ denotes the Fermi wavelength.
	If both the dimensionless interaction strength $(g_0 g)^2/v$ and the ratio between the Fermi velocity and the velocity of the emergent gauge field are of order $1$ -- which is typically the case for the emergent gauge field \cite{Witczak-Krempa-Kim-GaugefieldFluctuations3D-2010} -- this is a large number.
	For the electromagnetic gauge field this quantity is not necessarily large.
	A direct comparison to that case is, however, not strictly applicable since the electromagnetic gauge field propagates through all of spacetime and not just the bulk of the TMI.
	For the non-interacting TI one would nevertheless expect the fluctuations of the electromagnetic vector potential to be suppressed by the smallness of the fine-structure constant and the ratio $v_F/c$.
	
	In total we find that 
	\begin{equation}
		\rho_D(T) \sim  \frac{T^{*}}{\mu^2} \begin{cases}
			\displaystyle x \log\left(1/x\right) & T \ll T^{*} \\[0.5em]
			\displaystyle x^{-1} & T^{*} \ll T \ll T'' \\[0.5em]
			\displaystyle x^{-2} & T'' \ll T
		\end{cases}.
	\end{equation}
	The exact temperature dependence is shown in Fig.~\ref{fig:rho_D_nonlog}.
    Notably, we see here that the effect is maximal for a temperature of order $T^{*}$, which coincides with the point at which the bare part of the fluctuation propagator equals the magnitude of the Landau damping term.
	Alternatively, one can fix $y = T/T'$ and consider the integral as a function of $x = \ell^2 y $ where $\ell \coloneqq L_z\sqrt{T' \alpha}$ is the dimensionless thickness of the system.
	When $y \ll 1$, the resistivity can be expressed as a scaling function of this dimensionless length only, satisfying $\rho_{D}(\ell) \sim \mu^{-2} T' \log(1/\ell)$ for $\ell \ll 1/\sqrt{y}$ and $\rho_{D}(\ell) \sim \mu^{-2} T' \ell^{-5}$ for $\ell \gg 1/y$.
	Hence, the low-temperature regime can also be interpreted as the thin (two-dimensional) limit and the high-temperature one is the thick (three-dimensional) limit.
	
	In contrast to Ref.~\cite{Witczak-Krempa-Kim-GaugefieldFluctuations3D-2010}, we find that the fluctuations are characterized by dynamical critical exponents $z=3$ or $z=2$ in these regimes respectively, which can be seen by considering the limits $L_z \abs{\v{q}} \ll 1$ and $L_z \abs{\v{q}} \gg 1$ in Eq.~\eqref{eq:D_12}.
	The fluctuations in this system therefore exhibit a scaling behavior that for low temperatures resembles that of a two-dimensional spin liquid \cite{Lee-Nagaosa-GaugeTheoryNormal-1992,Lee-Wen-DopingMottInsulator-2006,Rantner-Wen-ElectronSpectralFunction-2001}, while at higher temperatures it is similar to that of quantum Hall bilayer systems \cite{Kim-Millis-GaugeDragHalffilled-1999a,Kim-DasSarma-BilayerPairedQuantum-2001,Ussishkin-Stern-CoulombDragCompressible-1997,Sakhi-Sakhi-CoulombDragDoublelayer-1997}.
	This scaling behavior is reflected in the thermal drag resistivity.
	Importantly, there is a temperature regime in which one can probe a quantum spin liquid which is effectively two-dimensional although the gauge field propagates in $3+1$ dimensions, thus evading the Polyakov confinement mechanism that usually spoils the existence of such states \cite{Polyakov-Polyakov-QuarkConfinementTopology-1977}. 
	A two-dimensional Fermi surface coupled to $z=3$ fluctuations is, however, known to produce a non-Fermi liquid self-energy \cite{Kim-Lee-GaugeinvariantResponseFunctions-1994,Nave-Lee-TransportPropertiesSpinon-2007a}.
    The low-temperature limit may therefore after all lie outside the regime of validity of our approximations.
    We do not address the stability of this state here, and refer the reader to Refs.~\cite{Kim-Lee-GaugeinvariantResponseFunctions-1994,Altshuler-Millis-LowenergyPropertiesFermions-1994,Lee-Lee-LowenergyEffectiveTheory-2009,Metlitski-Sachdev-QuantumPhaseTransitions-2010} for a more elaborate discussion of the resulting non-Fermi liquid.
	
	\section{Conclusion}\label{sec:conc}
	
	In this paper, we have derived an effective theory for a topological Mott insulator (TMI), including the effect of gapless gauge-field fluctuations in its bulk and their interactions with the gapless surface spinons.
	Using the functional-integral formalism we derived the thermal linear response tensor in the Gaussian-fluctuation approximation.
	This derivation revealed several new diagrams inherent to theories with non-local couplings between the fermions and the fluctuating bosons besides the familiar Aslamazov-Larkin, Maki-Thompson and self-energy diagrams.
	By proving the Ward identity related to energy conservation we demonstrate that all the Gaussian-level diagrams are needed to produce a physically meaningful transport theory.
	This formalism may prove useful for calculating the thermal conductivity, even in contexts beyond the present one.
	Future work should explore whether these additional diagrams produce qualitatively new corrections to the thermal conductivity or even other linear-response quantities.
	
	We used this formalism to compute the thermal drag resistivity that is mediated by the gapless gauge-field fluctuations in the bulk.
	This quantity is determined solely by the Aslamazov-Larkin diagrams that connect the top and bottom surfaces of the TMI.
	The temperature dependence of the drag resistivity is qualitatively different from that of the familiar Coulomb-mediated drag \cite{Narozhny-Levchenko-CoulombDrag-2016} and reflects its origin being the emergent gauge-field fluctuations.
	Indeed, because the transverse gauge-field fluctuations are Landau-damped but not statically screened, the inter-surface propagators at long wavelengths are dominated by the Landau damping. 
    The consequence of this is that the drag resistivity is peaked once the bare propagator is comparable to the Landau damping rather than being suppressed by screening, giving rise to a crossover temperature of order $\chi_0 \gamma^{-1} L^{-2}_z$ where $\chi_0$ is the bare gauge field stiffness and $\gamma$ is the Landau damping parameter.
    Such a behavior would neither be expected if the drag were mediated by for instance phonons.
	At the lowest temperatures the thermal drag resistivity scales as $\rho_{D} \sim T\log(1/T)$.
	This crosses over into a large-temperature behavior $\sim 1/T^2$ via an intermediate one $\sim 1/T$, depending on the thickness of the TMI, the interaction strength between the gauge field and the fermions as well as the ratio of the gauge-field velocity to the Fermi velocity.
	We show this by deriving the complete crossover function describing the temperature dependence of the thermal drag resistivity.
	In combination with standard transport quantities, this effect may prove useful in probing fractionalized TIs whose topologically protected surface states are coupled through an emergent gauge field in the bulk.

	\begin{acknowledgments}
	We acknowledge support from the Norwegian Research Council through Grant No. 262633, ``Center of Excellence on Quantum Spintronics” and COST Action CA21144 ``Superconducting Nanodevices and Quantum Materials for Coherent Manipulation".
	\end{acknowledgments}
	
	\appendix
	
	\onecolumngrid
	
	\section{Derivation of Gaussian-level diagrams}\label{app:diagrams}
	
	In this appendix we provide some details on the derivation of the Gaussian-level fluctuation diagrams.
	
	\subsection{Bare energy current vertices}
	
	To be able to compute the linear response to a thermal gradient we need the bare vertices that couple to the gauge field $\h_{\mu}$.
	For the bare spinon sector of the action we can use Eq.~\eqref{eq:Tmunu}.
	In real space this yields
	\begin{equation}
		T^{00}(x) = \sum_{\alpha} s_{\alpha} v_F \psi^{\dagger}_{\alpha}(x) \bm{\sigma} \cdot \big\{ \hat{\v{z}} \times (-\iu \overset{\leftrightarrow}{\bm{\nabla}} ) \big\} \psi_{\alpha}(x) - \mu \psi_{\alpha}^{\dagger}(x) \psi_{\alpha}^{\mathstrut}(x),
	\end{equation}
	and
	\begin{equation}
		T^{k0}(x) = - \frac{v_F}{2} \sum_{\alpha} s_{\alpha}  \Big[ \psi^{\dagger}_{\alpha}(x) \epsilon^{ijk} \sigma_{i} \hat{z}_{j} \partial_{\tau} \psi_{\alpha}^{\mathstrut}(x) - \partial_{\tau} \psi^{\dagger}_{\alpha}(x) \epsilon^{ijk} \sigma_{i} \hat{z}_{j} \psi_{\alpha}^{\mathstrut}(x) \Big].
	\end{equation}
	In momentum space we find
	\begin{equation}
		T^{\mu0}(x) = \frac{1}{\beta V} \sum_{q} \e^{\iu q \cdot x} T^{\mu0}(q)  = \frac{1}{\beta V} \sum_{k q} \sum_{\alpha} \e^{\iu q \cdot x} \psi^{\dagger}_{\alpha}(k) \gamma^{\mu}_{\alpha}(k+q,k) \psi^{\mathstrut}_{\alpha}(k+q), 
	\end{equation}
	where
	\begin{equation}
		\gamma^{\nu}_{\alpha}(k+q,k) = \begin{cases}
			s_{\alpha} v_F \bm{\sigma} \cdot \hat{\v{z}} \times (\v{k} + \v{q}/2) - \mu & \nu = 0 \\
			s_{\alpha} v_F \epsilon^{ijk} \sigma_i \hat{z}_{j} (k_0 + q_0/2) & \nu = k
		\end{cases}.
	\end{equation}
	The momentum space vertex is related to the real-space one as
	\begin{equation}
		\gamma^{\mu}_{\alpha}(x,y;z) = \frac{1}{(\beta V)^2} \sum_{kq} \e^{\iu k \cdot (x-y) + \iu q \cdot (x-z)} \gamma^{\mu}_{\alpha}(k+q,k).
	\end{equation}
%	For later reference we will also introduce a matrix vertex defined by
%	\begin{equation}
%		\hat{\gamma}_{\alpha}^{\mu}(x,y;z) \coloneqq - \frac{\delta \mathcal{G}^{-1}_{0}[\h](x,y)}{\delta \h^{\alpha}_{\mu}(z)} \biggr\lvert_{\h=0} = \begin{pmatrix}
%			\delta_{\alpha,1} \gamma_{1}^{\mu}(x,y;z) & \\
%			& \delta_{\alpha,2}\gamma_{2}^{\mu}(x,y;z)
%		\end{pmatrix},
%	\end{equation}
%	so that $\hat{\gamma}^{\mu} \coloneqq \sum_{\alpha} \hat{\gamma}^{\mu}_{\alpha} = \mathrm{diag} (\gamma_{1}^{\mu}, \gamma_{2}^{\mu})$.
	By performing the contraction with $q_{\mu} = (q_0, -\v{q})$ one easily finds that
	\begin{equation}\label{eq:gamma_bare_contraction}
		q_{\mu} \gamma^{\mu}_{\alpha}(k-q,k) = (k_0-q_0) \mathcal{G}^{-1}_{0\alpha}(k) - k_0 \mathcal{G}^{-1}_{0\alpha}(k-q).
	\end{equation} 
	
	At this point we see that $T^{00}$ is just the Hamiltonian density of the theory relative to the chemical potential $\mu$.
	The interactions between the fermions and the gauge fields do also contribute to $T^{00}$, and hence produce a coupling to $\h_{0}$.
	We call these the ``mixed" vertices since they correspond to the mixed double derivative
	\begin{equation}
		\gamma_{\perp \alpha}^{\mu}(y_1,y_2;x,z) \coloneqq - \frac{\delta^2 \mathcal{G}^{-1}_{\alpha}[\bm{a},\h](y_1,y_2)}{\delta a_{\alpha} (z) \delta \h_{\mu}^{\alpha}(x) } \biggr\lvert_{a,\h=0},
	\end{equation}
	The zeroth component of this vertex is given by
	\begin{equation}\label{eq:gamma_0_perp}
		\gamma^{0\alpha}_{\perp}(y_1,y_2;x,z) = \delta(y_1-y_2) \delta(y_1-x) \gamma^{\perp}_{\alpha}(y_1,z),
	\end{equation}
	where $\gamma^{\perp}_{\alpha}(y,x) \coloneqq (\beta V)^{-1} s_{\alpha} \sum_{q} \e^{\iu q \cdot (y-x)} v_F \hat{\v{q}} \cdot \bm{\sigma}$.
	Because of the delta function $\delta(y_1-y_2)$ we will often write simply $\gamma_{\perp}^{\mu}(y_1,y_2;x,z) = \delta(y_1-y_2) \gamma_{\perp}^{\mu}(y_1;x,z)$.
	
	The rest of the terms coupling to the external $\h_{\mu}$ field have to be determined by performing the minimal coupling $\v{p}\to \v{p} + \bm{\h} \partial_{\tau}$ introduced by Refs.~\cite{Tatara-Tatara-ThermalVectorPotential-2015,Saleem-Saleem-KeldyshTheoryThermal-2024}.
	First of all, we note that the introduction of $\h_{0}$ through the coupling above introduces a term $\int \D x T^{00} \h_{0} $ in the action. 
	Performing the minimal coupling inside $T^{00}$ here induces a coupling between $\h_{0}$ and $\h_{j}$, giving rise to a ``diamagnetic" coupling of the form
	\begin{equation}
		S_{\mathrm{dia}} = \int \D x \int \D x' \int \D y \int \D y' \sum_{\alpha} \psi^{\dagger}_{\alpha}(y) \Gamma^{\mu\nu}_{\alpha}(y,y';x,x') \psi_{\alpha}^{\mathstrut}(y') \h_{\mu}^{\alpha}(x) \h_{\nu}^{\alpha}(x'),
	\end{equation}
	where $\Gamma^{j0}_{\alpha} = \Gamma^{0j}_{\alpha}$ and 
	\begin{equation}
		\Gamma^{j0}_{\alpha}(y,y';x,x') = \delta(x-x') \gamma^{j}_{\alpha}(y,y';x).
	\end{equation}
	This is the analog of the standard diamagnetic coupling in electromagnetic linear response theory \cite{Schrieffer-Schrieffer-TheorySuperconductivity-1999}. 
	Similarly, a coupling between $\h_{0}$ and $\h_{j}$ is induced by doing the minimal coupling inside the contribution to the stress tensor coming from the interaction between the fermions and the fluctuating gauge field.
	This is given by
	\begin{equation}\label{eq:Gamma0j_realspace}
		\Gamma^{0j}_{\perp\alpha}(y;x,x',z) = \delta(x-y) \gamma^{j}_{\perp\alpha}(y;x',z),
	\quad \text{or equivalently, }\quad
		\Gamma^{j0}_{\perp\alpha}(y;x,x',z) = \delta(x'-y) \gamma^{j}_{\perp \alpha}(y;x,z).
	\end{equation}
	
	Computing $\gamma^{j}_{\perp\alpha}(y;x,z)$ requires a bit more care.
	To derive this we first write the interaction between the spinons and the gauge field in its local form, i.e.,
	\begin{equation}
		S_{\mathrm{int}}[\bm{\h}=0] = g \int \D\tau \int \D^2 y \int \D^2 z \sum_{\alpha} \psi^{\dagger}_{\alpha}(\tau,\v{y}) \gamma^{\perp}_{\alpha}(\v{y}-\v{z}) \psi_{\alpha}(\tau,\v{y}) a_{\alpha}(\tau,\v{z}),
	\end{equation}
	where we have written $\gamma^{\perp}_{\alpha}(y,z) = \delta(y_0-z_0) \gamma^{\perp}_{\alpha}(\v{y}-\v{z})$.
	By using the fact that the operator $\e^{\v{r} \cdot \bm{\nabla}}$ translates the argument of the function it acts on by $\v{r} = \v{y}-\v{z}$ we can write 
	\begin{equation}
		\int \D^2 z \, \gamma^{\perp}_{\alpha}(\v{y}-\v{z}) a_{\alpha}(\tau,\v{z}) = \int \D^2 z \, \gamma^{\perp}_{\alpha}(\v{y}-\v{z}) \e^{-\iu \v{r} \cdot \v{p}} a_{\alpha}(\tau,\v{y}),
	\end{equation}
	where $\v{p} = -\iu \bm{\nabla}$ is the momentum operator.
	At this point we can perform the minimal substitution $\v{p}\to\v{p} + \bm{\h}^{\alpha} \partial_{\tau}$.
	In order to identify $a_{\alpha}$ at $\v{z}$ again we must pull the translation operator to the right of the new term acquired by the minimal substitution.
	This yields the path-ordered exponential
	\begin{equation}\label{eq:path_ordered_exp}
		\int \D^2 z \, \gamma^{\perp}_{\alpha}(\v{y}-\v{z}) a_{\alpha}(\tau,\v{z}) \to \int \D^2 z \, \gamma^{\perp}_{\alpha}(\v{y}-\v{z}) \mathcal{P} \exp\left( \iu \int_{\v{y}}^{\v{z}} \D \v{x} \cdot \bm{\h}^{\alpha}(\tau,\v{x}) \partial_{\tau} \right) a_{\alpha}(\tau,\v{z}),
	\end{equation}
    where $\mathcal{P}$ is the path-ordering operator. 
	This expression can be expanded in powers of $\bm{\h}$ to obtain $\gamma^{j}_{\perp\alpha}(y;x,z)$.
	Approximating the line integral as the straight line from $\v{z}$ to $\v{y}$ we find
	\begin{align}
		\gamma_{\perp\alpha}^{j}(y;x,z) &= - \iu \int_{0}^{1} \D s \, \delta( \v{x} - \v{z} (1-s) - \v{y} s ) (y-z)^{j} \partial_{\tau_z} \left[ \delta(x_0-z_0) \gamma^{\perp}_{\alpha}(y,z) \right] \notag \\
		&= \frac{1}{(\beta V)^2} \sum_{pq} \e^{\iu p \cdot (y-z) + \iu q \cdot (z-x)} \gamma_{\perp\alpha}^{j}(p-q,p),
	\end{align}
	where
	\begin{equation}
		\gamma_{\perp\alpha}^{j}(p-q,p) = - (p_0-q_0) \int_{0}^{1} \D s \frac{\partial \gamma_{\alpha}^{\perp}}{\partial p_{j}}(p-sq).
	\end{equation}
	Similarly, Eq.~\eqref{eq:gamma_0_perp} implies that $\gamma^{0}_{\perp\alpha}(p-q,p) = \gamma^{\perp}_{\alpha}(p-q)$, that is, $\gamma^{\perp}$ inherits the momentum-dependence of the first slot of $\gamma^{0}_{\perp}$.
	Together the contraction of these vertices satisfies
	\begin{equation}
		q_{\mu} \gamma_{\perp\alpha}^{\mu}(p-q,p) = p_0 \gamma^{\perp}_{\alpha}(p-q) - (p_0-q_0) \gamma^{\perp}_{\alpha}(p).
	\end{equation}
	%As above, we can introduce the matrix vertex $\hat{\gamma}^{\mu}_{\perp} \coloneqq \sum_{\alpha} \hat{\gamma}^{\mu}_{\perp\alpha}$ which satisfies an analogous identity. 
	
	Lastly, we can derive the second-order expansion of Eq.~\eqref{eq:path_ordered_exp} which gives rise to $\Gamma^{ij}_{\perp}(y;x,x',z)$.
	Here the path ordering becomes important because the derivatives $\partial_{\tau}$ can act on both $a_{\alpha}$ as well as $\h_{\mu}$.
	Doing the expansion to second order yields
	\begin{align}
		S_{\mathrm{int}}^{(2)}[\bm{\h}] &= g\int \D \tau \int \D^2 y \int \D^2 z \sum_{\alpha} \psi_{\alpha}^{\dagger}(\tau,\v{y}) \gamma_{\alpha}^{\perp}(\v{y}-\v{z}) \psi_{\alpha}^{\mathstrut}(\tau,\v{y}) \iu (y - z)^{i} \iu (y-z)^{j} \notag \\
		&\times \int_{0}^{1}\D t \int_{0}^{t} \D s \Big[ \h_{i}^{\alpha}(\tau,\v{z}+s \v{r}) \h_{j}^{\alpha}(\tau,\v{z}+t \v{r}) \partial_{\tau}^2 a_{\alpha}(\tau,\v{z}) +  \h_{i}^{\alpha}(\tau,\v{z}+s \v{r}) \partial_{\tau}\h_{j}^{\alpha}(\tau,\v{z}+t \v{r}) \partial_{\tau} a_{\alpha}(\tau,\v{z}) \Big].
	\end{align}
	The momentum-space representation of this vertex is defined by 
	\begin{equation}
		\Gamma^{ij}_{\perp\alpha}(y;x,x',z) = \frac{1}{(\beta V)^3} \sum_{p q q'} \e^{\iu p \cdot (y-z) + \iu q \cdot (z-x) + \iu q' \cdot (z-x') } \Gamma^{ij}_{\perp\alpha}(p,q,q'),
	\end{equation}
	where $\Gamma^{ij}_{\perp\alpha}(p,q,q')$ is found to be 
	\begin{equation}
		\Gamma^{ij}_{\perp\alpha}(p,q,q') = \frac{p_0-q_0-q_0'}{2} \int_{0}^{1}\D s \int_{0}^{1} \D t \Big[ (p_0-q_0-q_0') - q_0 \Theta(s-t) - q_0' \Theta(t-s) \Big] \frac{\partial^2 \gamma^{\perp}_{\alpha}(p - sq - t q')}{\partial p_i \partial p_j},
	\end{equation}
	and $\Theta(x)$ denotes the Heaviside step function.
	The momentum-space representation of the other components in Eq.~\eqref{eq:Gamma0j_realspace} read
	\begin{equation}
		\Gamma^{0j}_{\perp\alpha}(p,q,q') = -(p_0-q_0-q_0') \int_{0}^{1} \D s \frac{\partial \gamma^{\perp}_{\alpha}}{\partial p_j}(p-q-sq'),
	\end{equation}
	and
	\begin{equation}
		\Gamma^{j0}_{\perp\alpha}(p,q,q') = -(p_0-q_0-q_0') \int_{0}^{1} \D s \frac{\partial \gamma^{\perp}_{\alpha}}{\partial p_j}(p-q'-sq).
	\end{equation}
	Combined, the contraction of this vertex is given by
	\begin{equation}\label{eq:Gamma_contract}
		q_{\mu} \Gamma^{\mu\nu}_{\perp\alpha}(p,-q,q) = p_0 \left[ \gamma^{\nu}_{\perp\alpha}(p-q,p) - \gamma^{\nu}_{\perp\alpha}(p,p+q) \right] + 2 q_0 \left( 1 - \delta^{\nu0} \right) \gamma^{\nu}_{\perp\alpha}(p,p).
	\end{equation}
	%Again we can introduce a matrix vertex $\hat{\Gamma}^{\mu\nu}_{\perp} = \sum_{\alpha} \hat{\Gamma}^{\mu\nu}_{\perp\alpha}$ with the $\alpha = 1,2 $ components on its diagonal that satisfies the corresponding matrix contraction identity. 
	
	The same method can be used to derive the bare vertices $\Lambda^{\mu}_{0}(p-q,p)$ and $\Gamma_{0}^{\mu\nu}(p,q,q')$.
	Since these derive from the bare part of the fluctuation propagator, they should be coupled to the ``bulk" component of the external gauge field $\h_{\mu}^{b}$.
	Deriving these vertices as above and performing the contractions shows that
	\begin{equation}\label{eq:Lambda_bare_contract}
		q_{\mu} \Lambda^{\mu}_{0}(p-q,p) = p_0 \mathcal{D}_{0}^{-1}(p-q) - (p_0-q_0) \mathcal{D}_{0}^{-1}(p),
	\end{equation}
	and
	\begin{equation}\label{eq:Xi_0_contract}
		q_{\mu} \Xi^{\mu\nu}_{0}(p,-q,q) = p_0 \left[ \Lambda^{\nu}_{0}(p-q,p) - \Lambda^{\nu}_{0}(p,p+q) \right] + 2 q_0 (1-\delta^{\nu0}) \Lambda^{\nu}_{0}(p,p).
	\end{equation}

	\subsection{Standard fluctuation diagrams}
	
	The Gaussian-fluctuation diagrams are given by the term
	\begin{equation}
		K_{\mathrm{fluc}}^{\mu\nu,\alpha\beta}(x,x') = \frac{1}{2} \frac{\delta^2}{\delta \h_{\mu}^{\alpha}(x) \delta \h_{\nu}^{\beta}(x')} \tr\log\left(-\beta \mathcal{D}^{-1}[\h]\right)\biggr\lvert_{\h=0},
	\end{equation}
	which gives rise to Eqs.~\eqref{eq:K_def} and \eqref{eq:vertices_def} of the main text.
	The standard fluctuation diagrams come from the $\h$ dependence of $\mathcal{D}^{-1}[\h] = \mathcal{D}^{-1}_{0}[\h]-\Pi[\h]$ arising from the fermion Green's functions $\mathcal{G}[\h]$ that sit inside $\Pi[\h]$.
	These involve the bare vertex $\gamma^{\mu}$ and are derived by following steps similar to those in Refs.~\cite{Lundemo-Sudbo-DivergentSpinConductivity-2026,Lundemo-Sudbo-FluctuationConductivityUltraclean-2026b}.
	Following the same procedure yields the standard set of AL, MT, SE and diamagnetic (DIA) diagrams which in the momentum-space representations are given by 
	\begin{align}
		K_{\mathrm{AL}}^{\mu\nu,\alpha\beta}(q) &= - \frac{1}{2\beta V} \sum_{p} \tr \left[ \Lambda^{\mu}_{\mathrm{fluc},\alpha}(p-q,p) \mathcal{D}(p) \Lambda^{\nu}_{\mathrm{fluc},\beta}(p,p-q) \mathcal{D}(p-q) \right], \\
		\begin{split}
			K_{\mathrm{MT}}^{\mu\nu,\alpha\beta}(q) &= - \frac{g^2}{(\beta V)^2} \delta_{\alpha\beta} \sum_{kp} \mathcal{D}_{\alpha\alpha}(p) \tr \Big[ \mathcal{G}_{\alpha}(k-q) \gamma^{\mu}_{\alpha}(k-q,k) \mathcal{G}_{\alpha}(k) \gamma^{\perp}_{\alpha}(-p) \\
			&\hspace{11.7em} \times \mathcal{G}_{\alpha}(k+p) \gamma^{\nu}_{\beta}(k+p,k+p-q) \mathcal{G}_{\alpha}(k+p-q) \gamma^{\perp}_{\alpha}(p) \Big],
		\end{split}\\
		\begin{split}
			K_{\mathrm{SE}}^{\mu\nu,\alpha\beta}(q) &= - \frac{g^2}{(\beta V)^2} \delta_{\alpha\beta}\sum_{kp} \mathcal{D}_{\alpha\alpha}(p) \tr \Big[ \mathcal{G}_{\alpha}(k) \gamma^{\mu}_{\alpha}(k,k+q) \mathcal{G}_{\alpha}(k+q) \gamma^{\nu}_{\beta}(k+q,k) \\
			 &\hspace{12em}\times\mathcal{G}_{\alpha}(k) \gamma^{\perp}_{\alpha}(-p) \mathcal{G}_{\alpha}(k+p) \gamma^{\perp}_{\alpha}(p) \Big] \\
			&\quad - \frac{g^2}{(\beta V)^2} \delta_{\alpha\beta} \sum_{kp}  \mathcal{D}_{\alpha\alpha}(p) \tr \Big[ \mathcal{G}_{\alpha}(k-q) \gamma^{\mu}_{\alpha}(k-q,k) \mathcal{G}_{\alpha}(k) \gamma^{\perp}_{\alpha}(-p) \\
			&\hspace{12em}\times \mathcal{G}_{\alpha}(k+p) \gamma^{\perp}_{\alpha}(p) \mathcal{G}_{\alpha}(k)  \gamma^{\nu}_{\beta}(k,k-q) \Big],
		\end{split}\\
		\begin{split}
			K_{\mathrm{DIA}}^{\mu\nu,\alpha\beta}(q) &= - \frac{g^2}{(\beta V)^2} \delta_{\alpha\beta}\delta^{\mu0} (1 - \delta^{\nu0}) \sum_{kp} \mathcal{D}_{\alpha\alpha}(p) \tr \Big[ \mathcal{G}_{\alpha}(k) \gamma^{\nu0}_{\alpha}(k,k) \mathcal{G}_{\alpha}(k) \gamma^{\perp}_{\alpha}(-p) \mathcal{G}_{\alpha}(k+p) \gamma^{\perp}_{\alpha}(p)  \Big] \\
			&\quad - \frac{g^2}{(\beta V)^2} \delta_{\alpha\beta} \delta^{\nu0} (1 - \delta^{\mu0}) \sum_{kp}  \mathcal{D}_{\alpha\alpha}(p) \tr \Big[ \mathcal{G}_{\alpha}(k) \gamma^{\mu0}_{\alpha}(k,k) \mathcal{G}_{\alpha}(k) \gamma^{\perp}_{\alpha}(-p) \mathcal{G}_{\alpha}(k+p) \gamma^{\perp}_{\alpha}(p)\Big].
		\end{split}
	\end{align}
	Here the AL vertex is the sum of the diagrams in Fig.~\ref{fig:diagrams} (b) and (c) which is given by
	\begin{equation}\label{eq:Lambda_fluc}
		\begin{split}
			\Big[\Lambda^{\mu}_{\mathrm{fluc},\alpha}(p,p-q)\Big]_{\delta_1 \delta_2} = &- \frac{g^2}{\beta V} \delta_{\alpha\delta_1} \delta_{\alpha\delta_2}\sum_{k} \tr\left[ \mathcal{G}_{\alpha}(k) \gamma^{\mu}_{\alpha}(k,k-q) \mathcal{G}_{\alpha}(k-q) \gamma^{\perp}_{\delta_{1}}(-p) \mathcal{G}_{\alpha}(p+k-q) \gamma^{\perp}_{\delta_2}(p-q) \right] \\
			&- \frac{g^2}{\beta V} \delta_{\alpha\delta_1} \delta_{\alpha\delta_2} \sum_{k} \tr\left[  \mathcal{G}_{\alpha}(k-p) \gamma^{\perp}_{\delta_{1}}(-p) \mathcal{G}_{\alpha}(k) \gamma^{\mu}_{\alpha}(k,k-q) \mathcal{G}_{\alpha}(k-q)  \gamma^{\perp}_{\delta_2}(p-q) \right].
		\end{split}
	\end{equation}
	In these equations the remaining fermion traces include only the trace over spin indices, and the $0$ subscript on $\mathcal{G}_{\alpha}$ has been omitted to avoid cluttering the notation.  
	The trace over the surface indices fixes the indices of the fermion Green's functions to equal the adjacent indices of the fluctuation propagator. 
	This enforces that all diagrams except the AL diagram are diagonal in the surface indices.
	The SE, MT and DIA diagrams are shown in Fig.~\ref{fig:diagrams} (f) and (g), (h), and (i) respectively, while the AL diagrams are the parts of the diagram in Fig.~\ref{fig:diagrams} (k) made up of the vertices in Fig.~\ref{fig:diagrams}~(b) and (c).
	
	\subsection{Anomalous fluctuation diagrams}
	
	The anomalous fluctuation diagrams come from the $\h$ dependence of $\mathcal{D}^{-1}[\h] = \mathcal{D}^{-1}_{0}[\h]-\Pi[\h]$ arising from the $\h$ dependence of the bare propagator $\mathcal{D}^{-1}_{0}[\h]$ as well as that of the vertices $\gamma^{\perp}[\h]$ that sit inside $\Pi[\h]$.
	The latter consist of the mixed AL vertices, the bubble with both external vertices being of the mixed type which we call $B^{\mu\nu}$, the bubble with the left vertex being of the mixed type which we call $L^{\mu\nu}$, the bubble with the right vertex being of the mixed type which we call $R^{\mu\nu}$, and lastly the diamagnetic bubble with only one mixed vertex which we call $O^{\mu\nu}$. 
	These are shown in Fig.~\ref{fig:diagrams} (d),(e) and (l)-(q) respectively. 
	To see where these contributions come from, we write the particle-hole bubble schematically as $g^2 \tr [ \mathcal{G} \gamma_{\perp} \mathcal{G} \gamma_{\perp} ]$ and act on it with the two functional derivatives $\delta_{1} \coloneqq \delta / \delta \h_{\mu}^{\alpha}(x)$ and $\delta_{2} \coloneqq \delta / \delta\h_{\nu}^{\beta}(x')$.
	This yields
	\begin{align}
		\Xi^{\mu\nu} -\Xi^{\mu\nu}_{0} &= - g^2 \delta_1\delta_2 \tr \left[ \mathcal{G}  \gamma_{\perp} \mathcal{G} \gamma_{\perp} \right] \phantom{\Big\{\Big\}} \\
	&= - g^2 \delta_1 \Big\{ \tr\left[ \delta_2 \mathcal{G} \gamma_{\perp} \mathcal{G}  \gamma_{\perp} \right] + \tr\left[  \mathcal{G}  \delta_2\gamma_{\perp} \mathcal{G} \gamma_{\perp} \right] + \tr\left[ \mathcal{G} \gamma_{\perp} \delta_2\mathcal{G} \gamma_{\perp} \right] + \tr\left[ \mathcal{G} \gamma_{\perp} \mathcal{G} \delta_2\gamma_{\perp}\right] \Big\} \\
	&= - g^2 \Big\{ \underbrace{\tr\left[ \delta_1 \delta_2 \mathcal{G} \gamma_{\perp} \mathcal{G}  \gamma_{\perp} \right]}_{\mathrm{SE}+\mathrm{DIA}} + \underbrace{\tr\left[ \delta_2 \mathcal{G}  \delta_1\gamma_{\perp} \mathcal{G} \gamma_{\perp} \right]}_{L} + \underbrace{\tr\left[  \delta_2 \mathcal{G} \gamma_{\perp} \delta_1\mathcal{G}  \gamma_{\perp} \right]}_{\mathrm{MT}} + \underbrace{\tr\left[ \delta_2 \mathcal{G} \gamma_{\perp} \mathcal{G} \delta_1\gamma_{\perp} \right]}_{L}   \\
	&\phantom{=-g^2} + \underbrace{\tr\left[ \delta_1 \mathcal{G}  \delta_2 \gamma_{\perp} \mathcal{G}  \gamma_{\perp} \right]}_{R} + \underbrace{\tr\left[ \mathcal{G}  \delta_1 \delta_2 \gamma_{\perp} \mathcal{G} \gamma_{\perp} \right]}_{O}  + \underbrace{\tr\left[  \mathcal{G} \delta_2 \gamma_{\perp} \delta_1\mathcal{G}  \gamma_{\perp} \right]}_{R} + \underbrace{\tr\left[ \mathcal{G}  \delta_2\gamma_{\perp} \mathcal{G} \delta_1 \gamma_{\perp} \right]}_{B}  \\
	&\phantom{=-g^2} + \underbrace{\tr\left[ \delta_1 \mathcal{G} \gamma_{\perp} \delta_2 \mathcal{G}  \gamma_{\perp} \right]}_{\mathrm{MT}} + \underbrace{\tr\left[ \mathcal{G}  \delta_1\gamma_{\perp} \delta_2\mathcal{G} \gamma_{\perp} \right]}_{L}   + \underbrace{\tr\left[ \mathcal{G} \gamma_{\perp} \delta_1 \delta_2 \mathcal{G}  \gamma_{\perp} \right]}_{\mathrm{SE}+\mathrm{DIA}} + \underbrace{\tr\left[ \mathcal{G}  \gamma_{\perp} \delta_2 \mathcal{G} \delta_1 \gamma_{\perp} \right]}_{L} \phantom{\Big\}} \\
	&\phantom{=-g^2} + \underbrace{\tr\left[ \delta_1  \mathcal{G} \gamma_{\perp} \mathcal{G}  \delta_2\gamma_{\perp} \right]}_{R} + \underbrace{\tr\left[ \mathcal{G}  \delta_1\gamma_{\perp} \mathcal{G} \delta_2  \gamma_{\perp} \right]}_{B} + \underbrace{\tr\left[ \mathcal{G} \gamma_{\perp} \delta_1\mathcal{G}  \delta_2 \gamma_{\perp} \right]}_{R} + \underbrace{\tr\left[ \mathcal{G}  \gamma_{\perp}  \mathcal{G} \delta_1 \delta_2\gamma_{\perp} \right]}_{O}  \Big\}.
	\end{align}
	
	After resolving these traces in real space and subsequently transforming to the momentum-space representation we find the mixed AL vertices
	\begin{equation}\label{eq:Lambda_mixed}
		\begin{split}
			\Big[\Lambda^{\mu}_{\mathrm{mixed},\alpha}(p,p-q)\Big]_{\delta_1 \delta_2} = &- \frac{g^2}{\beta V} \delta_{\alpha\delta_1} \delta_{\alpha\delta_2}\sum_{k} \tr\left[ \mathcal{G}_{\alpha}(k) \gamma^{\mu}_{\perp\delta_1}(-p,-p+q) \mathcal{G}_{\alpha}(k+p-q) \gamma^{\perp}_{\delta_2}(p-q) \right] \\
			&- \frac{g^2}{\beta V} \delta_{\alpha\delta_1} \delta_{\alpha\delta_2} \sum_{k} \tr\left[  \mathcal{G}_{\alpha}(k) \gamma^{\perp}_{\delta_{1}}(-p) \mathcal{G}_{\alpha}(k+p) \gamma^{\mu}_{\perp\delta_2}(p-q,p) \right],
		\end{split}
	\end{equation}
	and the anomalous bubble diagrams
	\begin{align}
		K_{B}^{\mu\nu,\alpha\beta}(q) &= - \frac{g^2}{(\beta V)^2} \delta_{\alpha\beta} \sum_{ kp} \mathcal{D}_{\alpha\alpha}(p) \tr \left[ \mathcal{G}_{\alpha}(k) \gamma_{\perp\alpha}^{\mu}(-p,-p-q) \mathcal{G}_{\alpha}(k+p+q) \gamma_{\perp\alpha}^{\nu}(p,p+q) \right], \\
		\begin{split}
			K_{L}^{\mu\nu,\alpha\beta}(q) &= - \frac{g^2}{(\beta V)^2} \delta_{\alpha\beta} \sum_{ kp}  \mathcal{D}_{\alpha\alpha}(p) \tr \left[ \mathcal{G}_{\alpha}(k) \gamma^{\nu}_{\alpha}(k,k-q) \mathcal{G}_{\alpha}(k-q) \gamma_{\perp\alpha}^{\mu}(-p,-p-q) \mathcal{G}_{\alpha}(k+p) \gamma^{\perp}_{\alpha}(p) \right] \\
			&\quad- \frac{g^2}{(\beta V)^2} \delta_{\alpha\beta} \sum_{ kp}  \mathcal{D}_{\alpha\alpha}(p) \tr \left[ \mathcal{G}_{\alpha}(k-p) \gamma^{\mu}_{\perp\alpha}(-p,-p-q) \mathcal{G}_{\alpha}(k+q) \gamma_{\alpha}^{\nu}(k+q,k) \mathcal{G}_{\alpha}(k) \gamma^{\perp}_{\alpha}(p) \right],
		\end{split}\\
		\begin{split}
			K_{R}^{\mu\nu,\alpha\beta}(q) &= - \frac{g^2}{(\beta V)^2} \delta_{\alpha\beta} \sum_{ kp}  \mathcal{D}_{\alpha\alpha}(p) \tr \left[ \mathcal{G}_{\alpha}(k) \gamma^{\mu}_{\alpha}(k,k+q) \mathcal{G}_{\alpha}(k+q) \gamma_{\perp\alpha}^{\nu}(-p,-p+q) \mathcal{G}_{\alpha}(k+p) \gamma^{\perp}_{\alpha}(p) \right] \\
			&\quad- \frac{g^2}{(\beta V)^2} \delta_{\alpha\beta} \sum_{ kp}  \mathcal{D}_{\alpha\alpha}(p) \tr \left[ \mathcal{G}_{\alpha}(k-p) \gamma^{\nu}_{\perp\alpha}(-p,-p+q) \mathcal{G}_{\alpha}(k-q) \gamma_{\alpha}^{\mu}(k-q,k) \mathcal{G}_{\alpha}(k) \gamma^{\perp}_{\alpha}(p) \right],
		\end{split}\\
		\begin{split}
			K_{O}^{\mu\nu,\alpha\beta}(q) &= - \frac{g^2}{2 (\beta V)^2} \delta_{\alpha\beta} \sum_{ kp}  \mathcal{D}_{\alpha\alpha}(p) \Big\{ \tr\left[ \mathcal{G}_{\alpha}(k) \gamma^{\perp}_{\alpha}(-p) \mathcal{G}_{\alpha}(k+p) \Gamma^{\mu\nu}_{\perp\alpha}(p,-q,q) \right] \\
			&\hspace{11.5em}+ \tr\left[ \mathcal{G}_{\alpha}(k) \gamma^{\perp}_{\alpha}(-p) \mathcal{G}_{\alpha}(k+p) \Gamma^{\nu\mu}_{\perp\alpha}(p,q,-q) \right] \Big\}.
		\end{split}
	\end{align}
	
	\section{Proof of the Ward identity}\label{app:ward}
	
	With the expressions from the previous section at hand, we can prove the Ward identity corresponding to the conservation of the total energy current due to a temperature gradient at a fixed surface $\beta$.
	As argued in the main text, this corresponds to showing that
	\begin{equation}
		q_{\mu} \sum_{\alpha=1,2,b} K^{\mu\nu,\alpha\beta}_{\mathrm{fluc}}(q) = 0.
	\end{equation}
	We begin with the contraction of the AL vertices. 
	By using Eq.~\eqref{eq:gamma_bare_contraction}, the contraction of the triangle vertices in Eq.~\eqref{eq:Lambda_fluc} is reduced to particle-hole bubbles with the $\gamma^{\perp}$ insertions.
	However, because of the asymmetric momentum-dependence of these insertions, the resulting contraction is given by
	\begin{equation}
		 q_{\mu} \sum_{\alpha=1,2} \Lambda_{\mathrm{fluc},\alpha}^{\mu}(p-q,p) =  \bm{1} \Big[ p_0 \tilde{\Pi}_{2}(p,q) - (p_0-q_0) \tilde{\Pi}_{1}(p,q) \Big],
	\end{equation}
	where $\bm{1}$ is a $2\times2$ identity matrix acting on the surface indices of the fluctuation propagator and the modified particle-hole bubbles are given by
	\begin{align}
		\tilde{\Pi}_{1}(p,q) &= \frac{g^2}{\beta V} \sum_{k} \tr \left[ \mathcal{G}_{\alpha}(k) \gamma^{\perp}_{\alpha}(-p) \mathcal{G}_{\alpha}(k+p-q) \gamma^{\perp}_{\alpha}(p-q) \right], \\
		\tilde{\Pi}_{2}(p,q) &= \frac{g^2}{\beta V} \sum_{k} \tr \left[ \mathcal{G}_{\alpha}(k) \gamma^{\perp}_{\alpha}(-p) \mathcal{G}_{\alpha}(k+p) \gamma^{\perp}_{\alpha}(p-q) \right].
	\end{align}
	On the other hand, the contraction of the mixed vertices in Eq.~\eqref{eq:Lambda_mixed} yields
	\begin{equation}
		q_{\mu} \sum_{\alpha=1,2} \Lambda_{\mathrm{mixed},\alpha}^{\mu}(p-q,p) =  \bm{1} \Big[ (p_0-q_0) \left( \tilde{\Pi}_{1}(p,q) + \Pi(p) \right) - p_0 \left( \Pi(p-q) + \tilde{\Pi}_{2}(p,q) \right)  \Big].
	\end{equation}
	Adding these to the contraction of the bare vertex in Eq.~\eqref{eq:Lambda_bare_contract} then yields
	\begin{equation}
		q_{\mu} \sum_{\alpha=1,2,b} \Lambda^{\mu}_{\alpha}(p,p-q) = p_0 \mathcal{D}^{-1}(p-q) - (p_0-q_0) \mathcal{D}^{-1}(p),
	\end{equation}
	where we have used that $\mathcal{D}^{-1} = \mathcal{D}_{0}^{-1} - \Pi$.
	Inserting this into the total AL diagram yields
	\begin{align}
		q_{\mu} \sum_{\alpha=1,2,b} K^{\mu\nu,\alpha\beta}_{\mathrm{AL}}(q) &= - \frac{1}{2\beta V} \sum_{p} \sum_{\alpha}\tr \left[ \mathcal{D}(p) q_{\mu} \Lambda^{\mu}_{\alpha}(p,p-q) \mathcal{D}(p-q) \Lambda^{\nu}_{\beta}(p-q,p) \right] \notag \\
		&= - \frac{1}{2\beta V} \sum_{p} \tr \left[ \mathcal{D}(p) \left\{ p_0 \mathcal{D}^{-1}(p-q) - (p_0-q_0) \mathcal{D}^{-1}(p) \right\}  \mathcal{D}(p-q) \Lambda^{\nu}_{\beta}(p-q,p) \right] \notag \\
		&= - \frac{1}{2\beta V} \sum_{p}  p_0 \tr \left[ \mathcal{D}(p) \left\{ \Lambda^{\nu}_{\beta}(p-q,p) - \Lambda^{\nu}_{\beta}(p,p+q) \right\} \right] \\
		&= - \frac{1}{2\beta V} \sum_{p}  p_0 \tr \left[ \mathcal{D}(p) \left\{ \Lambda^{\nu}_{0,\beta}(p-q,p) - \Lambda^{\nu}_{0,\beta}(p,p+q) \right\} \right] \label{eq:AL_contract_1}\\
		&\quad- \frac{1}{2\beta V} \sum_{p}  p_0 \tr \left[ \mathcal{D}(p) \left\{ \Lambda^{\nu}_{\mathrm{fluc},\beta}(p-q,p) - \Lambda^{\nu}_{\mathrm{fluc},\beta}(p,p+q) \right\} \right] \label{eq:AL_contract_2}\\
		&\quad- \frac{1}{2\beta V} \sum_{p}  p_0 \tr \left[ \mathcal{D}(p) \left\{ \Lambda^{\nu}_{\mathrm{mixed},\beta}(p-q,p) - \Lambda^{\nu}_{\mathrm{mixed},\beta}(p,p+q) \right\} \right]. \label{eq:AL_contract_3}
	\end{align}
	The term in Eq.~\eqref{eq:AL_contract_1} is cancelled by the part of the contraction of the bare bosonic bubble corresponding to the first term of Eq.~\eqref{eq:Xi_0_contract}.
	The contraction corresponding to the second term of Eq.~\eqref{eq:Xi_0_contract} will give a contact term multiplied by $2q_0$, which we will address towards the end of this section.
	The terms in Eqs.~\eqref{eq:AL_contract_2} and \eqref{eq:AL_contract_3} are cancelled by the contractions of all the other diagrams.
	In the following we will demonstrate this, using the short-hand notation $\sum_{\alpha} K^{\mu\nu,\alpha\beta} \equiv K^{\mu\nu}$ since all remaining diagrams come with the prefactor $\delta_{\alpha\beta}$.
	
	After computing the contraction of the MT and SE diagrams a partial contraction leaves the following terms
	\begin{subequations}
			\begin{align}
			q_{\mu} K^{\mu\nu}_{\mathrm{MT}+\mathrm{SE}}(q) &= \frac{g^2}{(\beta V)^2} \sum_{kp} \mathcal{D}_{\beta\beta}(p) \left( p_0 + q_0 \right) \tr \Big[ \mathcal{G}_{\beta}(k) \gamma^{\nu}_{\beta}(k,k-q) \mathcal{G}_{\beta}(k-q) \gamma^{\perp}_{\beta}(p) \mathcal{G}_{\beta}(k+p) \gamma^{\perp}_{\beta}(-p) \Big] \label{eq:MTSE_contract_1} \\
			&-\frac{g^2}{(\beta V)^2} \sum_{kp} \mathcal{D}_{\beta\beta}(p) \left( p_0 - q_0 \right) \tr \Big[ \mathcal{G}_{\beta}(k) \gamma^{\nu}_{\beta}(k,k-q) \mathcal{G}_{\beta}(k-q) \gamma^{\perp}_{\beta}(p) \mathcal{G}_{\beta}(k+p- q) \gamma^{\perp}_{\beta}(-p) \Big] \label{eq:MTSE_contract_2} \\
			& -\frac{g^2}{(\beta V)^2} \sum_{kp} k_0 \mathcal{D}_{\beta\beta}(p)  \tr \Big[ \mathcal{G}_{\beta}(k) \left\{  \gamma^{\nu}_{\beta}(k+q,k) -  \gamma^{\nu}_{\beta}(k,k-q) \right\} \mathcal{G}_{\beta}(k) \gamma^{\perp}_{\beta}(p) \mathcal{G}_{\beta}(k+p) \gamma^{\perp}_{\beta}(-p) \Big]. \label{eq:MTSE_contract_3}
		\end{align}
	\end{subequations}
	For $\nu=0$, the term in Eq.~\eqref{eq:MTSE_contract_3} is cancelled by $q_{j} K^{j 0}_{\mathrm{DIA}}(q)$.
	However for $\nu=j$, this term is equal to $q_{0} K^{0j}_{\mathrm{DIA}}(q)$ and these terms add up to give a contact term multiplied by $2q_0$.
	As above, this contact term will be addressed at the end of this section.
	The remaining terms in Eq.~\eqref{eq:MTSE_contract_1} and \eqref{eq:MTSE_contract_2} contain three fermion Green's functions and thus must be canceled by the contraction of $K_{L}^{\mu\nu}$ or the standard AL diagrams.
	Indeed, we find that
	\begin{subequations}
		\begin{align}
			q_{\mu} K^{\mu\nu}_{L}(q) &= \frac{g^2}{(\beta V)^2} \sum_{kp} \mathcal{D}_{\beta\beta}(p) p_0 \Big\{ \tr \left[ \mathcal{G}_{\beta}(k)\gamma^{\nu}_{\beta}(k,k-q) \mathcal{G}_{\beta}(k-q) \gamma^{\perp}_{\beta}(-p-q) \mathcal{G}_{\beta}(k+p) \gamma^{\perp}_{\beta}(p) \right] \label{eq:L_contract_1} \\
			&\hspace{9.7em}+\tr \left[ \mathcal{G}_{\beta}(k-p) \gamma^{\perp}_{\beta}(-p-q) \mathcal{G}_{\beta}(k+q)\gamma^{\nu}_{\beta}(k+q,k) \mathcal{G}_{\beta}(k) \gamma^{\perp}_{\beta}(p) \right] \Big\} \label{eq:L_contract_2} \\
			&-\frac{g^2}{(\beta V)^2} \sum_{kp} \mathcal{D}_{\beta\beta}(p) \left(p_0+q_0\right) \Big\{ \tr \left[ \mathcal{G}_{\beta}(k)\gamma^{\nu}_{\beta}(k,k-q) \mathcal{G}_{\beta}(k-q) \gamma^{\perp}_{\beta}(-p) \mathcal{G}_{\beta}(k+p) \gamma^{\perp}_{\beta}(p) \right] \label{eq:L_contract_3} \\
			&\hspace{12.7em}+\tr \left[ \mathcal{G}_{\beta}(k-p) \gamma^{\perp}_{\beta}(-p) \mathcal{G}_{\beta}(k+q) \gamma^{\nu}_{\beta}(k+q,k) \mathcal{G}_{\beta}(k) \gamma^{\perp}_{\beta}(p) \right] \Big\}. \label{eq:L_contract_4}
		\end{align}
	\end{subequations}
	Performing the shift $k\to k-q$ and relabelling $p\to-p$ in Eq.~\eqref{eq:L_contract_4} shows that Eqs.~\eqref{eq:L_contract_3} and \eqref{eq:L_contract_4} cancel against Eqs.~\eqref{eq:MTSE_contract_1} and \eqref{eq:MTSE_contract_2}.
	Moreover the terms in Eqs.~\eqref{eq:L_contract_1} and \eqref{eq:L_contract_2} cancel against that of Eq.~\eqref{eq:AL_contract_2}.
	
	Next we consider the contraction of $K_{\mathrm{R}}^{\mu\nu}$.
	Having the mixed vertex on the right-hand side means that the contraction with the external momentum from the left reduces the number of Green's functions in the trace by one, so that the resulting trace has the same number of fermion Green's functions as $K^{\mu\nu}_{B}$ and the term in Eq.~\eqref{eq:AL_contract_3}.
	After some algebraic manipulations we find that
	\begin{subequations}
		\begin{align}
			q_{\mu} K^{\mu\nu}_{R}(q) &= - \frac{g^2}{(\beta V)^2} \sum_{kp} \mathcal{D}_{\beta\beta}(p)  \Big\{ (p_0-q_0) \tr \left[ \mathcal{G}_{\beta}(k-p)\gamma^{\nu}_{\perp\beta}(-p,-p+q) \mathcal{G}_{\beta}(k-q) \gamma^{\perp}_{\beta}(p)\right] \label{eq:R_contract_1}  \\
			&\hspace{12.2em}- p_0 \tr \left[ \mathcal{G}_{\beta}(k)\gamma^{\nu}_{\perp\beta}(-p,-p+q) \mathcal{G}_{\beta}(k+p) \gamma^{\perp}_{\beta}(p)\right] \Big\}. \label{eq:R_contract_2} 
		\end{align}
	\end{subequations}
	Moreover the contraction of $K^{\mu\nu}_{B}$ reads
	\begin{subequations}
		\begin{align}
			q_{\mu} K^{\mu\nu}_{B}(q) &= \frac{g^2}{(\beta V)^2} \sum_{kp} \mathcal{D}_{\beta\beta}(p)   \Big\{ (p_0-q_0) \tr \left[ \mathcal{G}_{\beta}(k) \gamma^{\perp}_{\beta}(p)  \mathcal{G}_{\beta}(k-p+q) \gamma^{\nu}_{\perp\beta}(-p,-p+q) \right] \label{eq:B_contract_1}  \\
			&\hspace{11.5em}+ p_0 \tr \left[ \mathcal{G}_{\beta}(k) \gamma^{\perp}_{\beta}(-p-q) \mathcal{G}_{\beta}(k+p+q) \gamma^{\nu}_{\perp\beta}(p,p+q)  \right] \Big\}, \label{eq:B_contract_2} 
		\end{align}
	\end{subequations}
	while Eq.~\eqref{eq:AL_contract_3} written out reads
	\begin{subequations}
		\begin{align}
			\frac{1}{\beta V} \sum_{p} p_0 \mathcal{D}_{\beta\beta}(p) \Lambda^{\nu}_{\mathrm{mixed},\beta}(p,p+q) &= - \frac{g^2}{(\beta V)^2} \sum_{kp} p_0 \mathcal{D}_{\beta\beta}(p) \tr \Big[ \mathcal{G}_{\beta}(k) \gamma^{\nu}_{\perp\beta}(-p-q,-p) \mathcal{G}_{\beta}(k+p) \gamma^{\perp}_{\beta}(p) \Big] \\
			&- \frac{g^2}{(\beta V)^2} \sum_{kp} p_0 \mathcal{D}_{\beta\beta}(p) \tr \Big[ \mathcal{G}_{\beta}(k) \gamma^{\perp}_{\beta}(-p-q) \mathcal{G}_{\beta}(k+p+q)  \gamma^{\nu}_{\perp\beta}(p,p+q)  \Big].
		\end{align}
	\end{subequations}
	Adding these contractions now yields
	\begin{align}
		q_{\mu} K^{\mu\nu}_{R + B + \mathrm{AL}_{\mathrm{mixed}}}(q) &= \frac{g^2}{(\beta V)^2} \sum_{kp} p_0 \mathcal{D}_{\beta\beta}(p) \tr \Big[ \mathcal{G}_{\beta}(k) \left\{ \gamma^{\nu}_{\perp\beta}(-p,-p+q) - \gamma_{\perp\beta}^{\nu}(-p-q,-p) \right\} \mathcal{G}_{\beta}(k+p) \gamma^{\perp}_{\beta}(p)\Big]. \label{eq:RBmixed_contract}
	\end{align}
	Finally we consider the contraction of $K_{O}^{\mu\nu}(q)$ which, using Eq.~\eqref{eq:Gamma_contract}, is found to be
	\begin{subequations}
		\begin{align}
			q_{\mu} K^{\mu\nu}_{O}(q) &= - \frac{g^2}{(\beta V)^2} \sum_{kp} p_0 \mathcal{D}_{\beta\beta}(p) \tr \Big[ \mathcal{G}_{\beta}(k) \gamma_{\perp}(-p) \mathcal{G}(k+p) \left\{ \gamma^{\nu}_{\perp\beta}(p-q,p) - \gamma^{\nu}_{\perp\beta}(p,p+q) \right\} \Big] \label{eq:O_contract_1}\\
			&- 2 q_0 \left(1- \delta^{\nu0}\right) \frac{g^2}{(\beta V)^2} \sum_{kp} \mathcal{D}_{\beta\beta}(p) \tr\left[ \mathcal{G}_{\beta}(k) \gamma_{\perp}(-p) \mathcal{G}(k+p) \gamma^{\nu}_{\perp\beta}(p,p) \right]. \label{eq:O_contract_2}
		\end{align}
	\end{subequations}
	Upon letting $p\to-p$ and $k\to k +p $ in Eq.~\eqref{eq:O_contract_1} we see that it cancels against Eq.~\eqref{eq:RBmixed_contract}.
	
	The remaining term in Eq.~\eqref{eq:O_contract_2} vanishes for $\nu=0$, but for $\nu=j$ it is a contact term multiplied by $2 q_0$, just like the other contact terms that remain from the contraction of $\Xi_{0}$ and the sum of the conventional diagrams.
	In fact, it is easy to show that this contact term is nothing but the equilibrium thermal current of the system 
	\begin{equation}
		\langle T^{j0}(q=0) \rangle = \frac{1}{2} \frac{\delta}{\delta \h_{j}^{\beta}(q=0)} \tr\log(-\beta \mathcal{D}^{-1}[\h]) = \frac{1}{2} \frac{1}{\beta V} \sum_{p} \tr\left[ \mathcal{D}(p) \Lambda^{j}_{\beta}(p,p) \right].
	\end{equation}
	This term vanishes in thermal equilibrium, and hence the complete set of Gaussian-fluctuation diagrams obeys the ward identity $q_{\mu} K^{\mu\nu}(q) = 0$.
	We note that the presence of this contact term itself derives from the fact that only stationary gauge transformations of $\h_{\mu} $ form a $\mathrm{U}(1)$ group \cite{Kovtun-Kovtun-LecturesHydrodynamicFluctuations-2012,Herzog-Herzog-LecturesHolographicSuperfluidity-2009}.
	
	\section{Small-temperature asymptotic behavior of the resistivity}\label{app:asymptotic_integral}
	
\begin{figure}[t]
		\centering
		\includegraphics[width=0.5\textwidth]{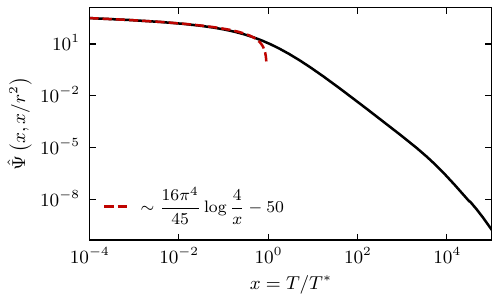}
		\caption{Scaling function $\Psi(x,x/r^2)/\Psi_0$ as a function of $x$ for $r=10^4$ together with the asymptotic approximation in Eq.~\eqref{eq:psi_asymptotics}.}
		\label{fig:Psi_low_x}
	\end{figure}

	Here we calculate the asymptotic behavior of the function $\Psi(x,x/r^2)$ as $x\ll1$ and $r\gg1$.
	In this regime, the upper limit of the $\nu$ integral of 
	\begin{equation}
		\Psi\left(x,\frac{x}{r^2}\right) = 2 \Psi_{0} \int_{0}^{\infty} \frac{\D \rho}{\rho^5} \int_{0}^{\rho/\sqrt{y}} \D \nu \frac{\nu^6}{\sinh^2(\nu/2)} \frac{1}{\sinh^2(\sqrt{x} \rho)} \frac{1}{(1 - \nu^2/\rho^4)^2 + 4 \nu^2/\rho^4 \coth^2(\sqrt{x}\rho)},
	\end{equation}
	can safely be put to $\infty$, meaning that the result should be independent of $r$.
	The sinh functions can be linearized in the integrand since the factor $\sinh^{-2}(\sqrt{x} \rho)$ suppresses the integrand exponentially for all $\rho \gtrsim 1/\sqrt{x}$.
	Doing this one finds
	\begin{equation}
		\Psi\left(x,\frac{x}{r^2}\right) \approx \frac{2\Psi_0}{x} \int_{0}^{\infty} \frac{\D \rho}{\rho^7} \int_{0}^{\infty} \D \nu \frac{\nu^6}{\sinh^2(\nu/2)} \left[ \left(1- \frac{\nu^2}{\rho^4}\right)^2 + \frac{4 \nu^2}{x \rho^6} \right]^{-1}.
	\end{equation}
	The integral over $\rho$ can be done approximately in the small and large $\rho$ limits respectively, and their sum can be expressed using an arbitrary intermediate momentum scale that separates these regimes.
    For $x\ll1$ the dependence on this scale drops out and leaves
	\begin{equation}
		\Psi\left(x,\frac{x}{r^2}\right) \approx \frac{\Psi_0}{3} \int_{0}^{\infty} \D \nu \frac{\nu^4}{\sinh^2(\nu/2)} \log\left(\frac{4}{\nu x}\right).
	\end{equation}
	Up to a constant which we determine numerically, this integral can be solved by differentiating under the integral sign, which yields
	\begin{equation}\label{eq:psi_asymptotics}
		\Psi\left(x,\frac{x}{r^2}\right) \approx \frac{16 \pi^4}{45} \Psi_0 \log\left(\frac{4}{x}\right) + \mathrm{const.},
	\end{equation}
	where $\mathrm{const.} \approx - 49.958 \times \Psi_{0}$.
	The exact function $\Psi(x,x/r^2)$ is shown together with this asymptotic approximation in Fig.~\ref{fig:Psi_low_x}.
	
	\twocolumngrid
	
	\bibliography{references_tmi}

\begin{thebibliography}{55}%
\makeatletter
\providecommand \@ifxundefined [1]{%
 \@ifx{#1\undefined}
}%
\providecommand \@ifnum [1]{%
 \ifnum #1\expandafter \@firstoftwo
 \else \expandafter \@secondoftwo
 \fi
}%
\providecommand \@ifx [1]{%
 \ifx #1\expandafter \@firstoftwo
 \else \expandafter \@secondoftwo
 \fi
}%
\providecommand \natexlab [1]{#1}%
\providecommand \enquote  [1]{``#1''}%
\providecommand \bibnamefont  [1]{#1}%
\providecommand \bibfnamefont [1]{#1}%
\providecommand \citenamefont [1]{#1}%
\providecommand \href@noop [0]{\@secondoftwo}%
\providecommand \href [0]{\begingroup \@sanitize@url \@href}%
\providecommand \@href[1]{\@@startlink{#1}\@@href}%
\providecommand \@@href[1]{\endgroup#1\@@endlink}%
\providecommand \@sanitize@url [0]{\catcode `\\12\catcode `\$12\catcode `\&12\catcode `\#12\catcode `\^12\catcode `\_12\catcode `\%12\relax}%
\providecommand \@@startlink[1]{}%
\providecommand \@@endlink[0]{}%
\providecommand \url  [0]{\begingroup\@sanitize@url \@url }%
\providecommand \@url [1]{\endgroup\@href {#1}{\urlprefix }}%
\providecommand \urlprefix  [0]{URL }%
\providecommand \Eprint [0]{\href }%
\providecommand \doibase [0]{https://doi.org/}%
\providecommand \selectlanguage [0]{\@gobble}%
\providecommand \bibinfo  [0]{\@secondoftwo}%
\providecommand \bibfield  [0]{\@secondoftwo}%
\providecommand \translation [1]{[#1]}%
\providecommand \BibitemOpen [0]{}%
\providecommand \bibitemStop [0]{}%
\providecommand \bibitemNoStop [0]{.\EOS\space}%
\providecommand \EOS [0]{\spacefactor3000\relax}%
\providecommand \BibitemShut  [1]{\csname bibitem#1\endcsname}%
\let\auto@bib@innerbib\@empty
%</preamble>
\bibitem [{\citenamefont {Mott}(2004)}]{Mott-Mott-MetalInsulatorTransitions-2004}%
  \BibitemOpen
  \bibfield  {author} {\bibinfo {author} {\bibfnamefont {N.}~\bibnamefont {Mott}},\ }\href {https://doi.org/10.1201/b12795} {\emph {\bibinfo {title} {Metal-{{Insulator Transitions}}}}}\ (\bibinfo  {publisher} {CRC Press},\ \bibinfo {address} {London},\ \bibinfo {year} {2004})\BibitemShut {NoStop}%
\bibitem [{\citenamefont {Maciejko}\ and\ \citenamefont {Fiete}(2015)}]{Maciejko-Fiete-FractionalizedTopologicalInsulators-2015}%
  \BibitemOpen
  \bibfield  {author} {\bibinfo {author} {\bibfnamefont {J.}~\bibnamefont {Maciejko}}\ and\ \bibinfo {author} {\bibfnamefont {G.~A.}\ \bibnamefont {Fiete}},\ }\bibfield  {title} {\bibinfo {title} {Fractionalized topological insulators},\ }\href {https://doi.org/10.1038/nphys3311} {\bibfield  {journal} {\bibinfo  {journal} {Nature Phys}\ }\textbf {\bibinfo {volume} {11}},\ \bibinfo {pages} {385} (\bibinfo {year} {2015})}\BibitemShut {NoStop}%
\bibitem [{\citenamefont {Florens}\ and\ \citenamefont {Georges}(2002)}]{Florens-Georges-QuantumImpuritySolvers-2002}%
  \BibitemOpen
  \bibfield  {author} {\bibinfo {author} {\bibfnamefont {S.}~\bibnamefont {Florens}}\ and\ \bibinfo {author} {\bibfnamefont {A.}~\bibnamefont {Georges}},\ }\bibfield  {title} {\bibinfo {title} {Quantum impurity solvers using a slave rotor representation},\ }\href {https://doi.org/10.1103/PhysRevB.66.165111} {\bibfield  {journal} {\bibinfo  {journal} {Phys. Rev. B}\ }\textbf {\bibinfo {volume} {66}},\ \bibinfo {pages} {165111} (\bibinfo {year} {2002})}\BibitemShut {NoStop}%
\bibitem [{\citenamefont {Florens}\ and\ \citenamefont {Georges}(2004)}]{Florens-Georges-SlaverotorMeanfieldTheories-2004}%
  \BibitemOpen
  \bibfield  {author} {\bibinfo {author} {\bibfnamefont {S.}~\bibnamefont {Florens}}\ and\ \bibinfo {author} {\bibfnamefont {A.}~\bibnamefont {Georges}},\ }\bibfield  {title} {\bibinfo {title} {Slave-rotor mean-field theories of strongly correlated systems and the {{Mott}} transition in finite dimensions},\ }\href {https://doi.org/10.1103/PhysRevB.70.035114} {\bibfield  {journal} {\bibinfo  {journal} {Phys. Rev. B}\ }\textbf {\bibinfo {volume} {70}},\ \bibinfo {pages} {035114} (\bibinfo {year} {2004})}\BibitemShut {NoStop}%
\bibitem [{\citenamefont {Lee}\ and\ \citenamefont {Lee}(2005)}]{Lee-Lee-U1GaugeTheory-2005}%
  \BibitemOpen
  \bibfield  {author} {\bibinfo {author} {\bibfnamefont {S.-S.}\ \bibnamefont {Lee}}\ and\ \bibinfo {author} {\bibfnamefont {P.~A.}\ \bibnamefont {Lee}},\ }\bibfield  {title} {\bibinfo {title} {U(1) gauge theory of the hubbard model: Spin liquid states and possible application to {$\ensuremath{\kappa}\mathrm{\text{\ensuremath{-}}}(\mathrm{BEDT}\mathrm{\text{\ensuremath{-}}}\mathrm{TTF}{)}_{2}{\mathrm{Cu}}_{2}(\mathrm{CN}{)}_{3}$}},\ }\href {https://doi.org/10.1103/PhysRevLett.95.036403} {\bibfield  {journal} {\bibinfo  {journal} {Phys. Rev. Lett.}\ }\textbf {\bibinfo {volume} {95}},\ \bibinfo {pages} {036403} (\bibinfo {year} {2005})}\BibitemShut {NoStop}%
\bibitem [{\citenamefont {Lee}\ and\ \citenamefont {Nagaosa}(1992)}]{Lee-Nagaosa-GaugeTheoryNormal-1992}%
  \BibitemOpen
  \bibfield  {author} {\bibinfo {author} {\bibfnamefont {P.~A.}\ \bibnamefont {Lee}}\ and\ \bibinfo {author} {\bibfnamefont {N.}~\bibnamefont {Nagaosa}},\ }\bibfield  {title} {\bibinfo {title} {Gauge theory of the normal state of high-{${\mathit{T}}_{\mathit{c}}$} superconductors},\ }\href {https://doi.org/10.1103/PhysRevB.46.5621} {\bibfield  {journal} {\bibinfo  {journal} {Phys. Rev. B}\ }\textbf {\bibinfo {volume} {46}},\ \bibinfo {pages} {5621} (\bibinfo {year} {1992})}\BibitemShut {NoStop}%
\bibitem [{\citenamefont {Rantner}\ and\ \citenamefont {Wen}(2001)}]{Rantner-Wen-ElectronSpectralFunction-2001}%
  \BibitemOpen
  \bibfield  {author} {\bibinfo {author} {\bibfnamefont {W.}~\bibnamefont {Rantner}}\ and\ \bibinfo {author} {\bibfnamefont {X.-G.}\ \bibnamefont {Wen}},\ }\bibfield  {title} {\bibinfo {title} {Electron spectral function and algebraic spin liquid for the normal state of underdoped high ${T}_{c}$ superconductors},\ }\href {https://doi.org/10.1103/PhysRevLett.86.3871} {\bibfield  {journal} {\bibinfo  {journal} {Phys. Rev. Lett.}\ }\textbf {\bibinfo {volume} {86}},\ \bibinfo {pages} {3871} (\bibinfo {year} {2001})}\BibitemShut {NoStop}%
\bibitem [{\citenamefont {Wen}(2002)}]{Wen-Wen-QuantumOrdersSymmetric-2002}%
  \BibitemOpen
  \bibfield  {author} {\bibinfo {author} {\bibfnamefont {X.-G.}\ \bibnamefont {Wen}},\ }\bibfield  {title} {\bibinfo {title} {Quantum orders and symmetric spin liquids},\ }\href {https://doi.org/10.1103/PhysRevB.65.165113} {\bibfield  {journal} {\bibinfo  {journal} {Phys. Rev. B}\ }\textbf {\bibinfo {volume} {65}},\ \bibinfo {pages} {165113} (\bibinfo {year} {2002})}\BibitemShut {NoStop}%
\bibitem [{\citenamefont {Hermele}\ \emph {et~al.}(2004)\citenamefont {Hermele}, \citenamefont {Senthil}, \citenamefont {Fisher}, \citenamefont {Lee}, \citenamefont {Nagaosa},\ and\ \citenamefont {Wen}}]{Hermele-Wen-Stability$U1$Spin-2004}%
  \BibitemOpen
  \bibfield  {author} {\bibinfo {author} {\bibfnamefont {M.}~\bibnamefont {Hermele}}, \bibinfo {author} {\bibfnamefont {T.}~\bibnamefont {Senthil}}, \bibinfo {author} {\bibfnamefont {M.~P.~A.}\ \bibnamefont {Fisher}}, \bibinfo {author} {\bibfnamefont {P.~A.}\ \bibnamefont {Lee}}, \bibinfo {author} {\bibfnamefont {N.}~\bibnamefont {Nagaosa}},\ and\ \bibinfo {author} {\bibfnamefont {X.-G.}\ \bibnamefont {Wen}},\ }\bibfield  {title} {\bibinfo {title} {Stability of {$U(1)$} spin liquids in two dimensions},\ }\href {https://doi.org/10.1103/PhysRevB.70.214437} {\bibfield  {journal} {\bibinfo  {journal} {Phys. Rev. B}\ }\textbf {\bibinfo {volume} {70}},\ \bibinfo {pages} {214437} (\bibinfo {year} {2004})}\BibitemShut {NoStop}%
\bibitem [{\citenamefont {Lee}\ \emph {et~al.}(2006)\citenamefont {Lee}, \citenamefont {Nagaosa},\ and\ \citenamefont {Wen}}]{Lee-Wen-DopingMottInsulator-2006}%
  \BibitemOpen
  \bibfield  {author} {\bibinfo {author} {\bibfnamefont {P.~A.}\ \bibnamefont {Lee}}, \bibinfo {author} {\bibfnamefont {N.}~\bibnamefont {Nagaosa}},\ and\ \bibinfo {author} {\bibfnamefont {X.-G.}\ \bibnamefont {Wen}},\ }\bibfield  {title} {\bibinfo {title} {Doping a {{Mott}} insulator: {{Physics}} of high-temperature superconductivity},\ }\href {https://doi.org/10.1103/RevModPhys.78.17} {\bibfield  {journal} {\bibinfo  {journal} {Rev. Mod. Phys.}\ }\textbf {\bibinfo {volume} {78}},\ \bibinfo {pages} {17} (\bibinfo {year} {2006})}\BibitemShut {NoStop}%
\bibitem [{\citenamefont {Nogueira}(2008)}]{Nogueira-Nogueira-DeconfinedQuantumCriticality-2008}%
  \BibitemOpen
  \bibfield  {author} {\bibinfo {author} {\bibfnamefont {F.~S.}\ \bibnamefont {Nogueira}},\ }\bibfield  {title} {\bibinfo {title} {Deconfined quantum criticality driven by {{Dirac}} fermions in {{SU}}(2) antiferromagnets},\ }\href {https://doi.org/10.1103/PhysRevB.77.195101} {\bibfield  {journal} {\bibinfo  {journal} {Phys. Rev. B}\ }\textbf {\bibinfo {volume} {77}},\ \bibinfo {pages} {195101} (\bibinfo {year} {2008})}\BibitemShut {NoStop}%
\bibitem [{\citenamefont {{Witczak-Krempa}}\ \emph {et~al.}(2014)\citenamefont {{Witczak-Krempa}}, \citenamefont {Chen}, \citenamefont {Kim},\ and\ \citenamefont {Balents}}]{Witczak-Krempa-Balents-CorrelatedQuantumPhenomena-2014}%
  \BibitemOpen
  \bibfield  {author} {\bibinfo {author} {\bibfnamefont {W.}~\bibnamefont {{Witczak-Krempa}}}, \bibinfo {author} {\bibfnamefont {G.}~\bibnamefont {Chen}}, \bibinfo {author} {\bibfnamefont {Y.~B.}\ \bibnamefont {Kim}},\ and\ \bibinfo {author} {\bibfnamefont {L.}~\bibnamefont {Balents}},\ }\bibfield  {title} {\bibinfo {title} {Correlated {{Quantum Phenomena}} in the {{Strong Spin-Orbit Regime}}},\ }\href {https://doi.org/10.1146/annurev-conmatphys-020911-125138} {\bibfield  {journal} {\bibinfo  {journal} {Annual Review of Condensed Matter Physics}\ }\textbf {\bibinfo {volume} {5}},\ \bibinfo {pages} {57} (\bibinfo {year} {2014})}\BibitemShut {NoStop}%
\bibitem [{\citenamefont {Pesin}\ and\ \citenamefont {Balents}(2010)}]{Pesin-Balents-MottPhysicsBand-2010}%
  \BibitemOpen
  \bibfield  {author} {\bibinfo {author} {\bibfnamefont {D.}~\bibnamefont {Pesin}}\ and\ \bibinfo {author} {\bibfnamefont {L.}~\bibnamefont {Balents}},\ }\bibfield  {title} {\bibinfo {title} {Mott physics and band topology in materials with strong spin--orbit interaction},\ }\href {https://doi.org/10.1038/nphys1606} {\bibfield  {journal} {\bibinfo  {journal} {Nature Phys}\ }\textbf {\bibinfo {volume} {6}},\ \bibinfo {pages} {376} (\bibinfo {year} {2010})}\BibitemShut {NoStop}%
\bibitem [{\citenamefont {{Witczak-Krempa}}\ \emph {et~al.}(2010)\citenamefont {{Witczak-Krempa}}, \citenamefont {Choy},\ and\ \citenamefont {Kim}}]{Witczak-Krempa-Kim-GaugefieldFluctuations3D-2010}%
  \BibitemOpen
  \bibfield  {author} {\bibinfo {author} {\bibfnamefont {W.}~\bibnamefont {{Witczak-Krempa}}}, \bibinfo {author} {\bibfnamefont {T.~P.}\ \bibnamefont {Choy}},\ and\ \bibinfo {author} {\bibfnamefont {Y.~B.}\ \bibnamefont {Kim}},\ }\bibfield  {title} {\bibinfo {title} {Gauge-field fluctuations in {{3D}} topological {{Mott}} insulators},\ }\href {https://doi.org/10.1103/PhysRevB.82.165122} {\bibfield  {journal} {\bibinfo  {journal} {Phys. Rev. B}\ }\textbf {\bibinfo {volume} {82}},\ \bibinfo {pages} {165122} (\bibinfo {year} {2010})},\ \Eprint {https://arxiv.org/abs/1007.1971} {arXiv:1007.1971 [cond-mat, physics:hep-th]} \BibitemShut {NoStop}%
\bibitem [{\citenamefont {Go}\ \emph {et~al.}(2012)\citenamefont {Go}, \citenamefont {{Witczak-Krempa}}, \citenamefont {Jeon}, \citenamefont {Park},\ and\ \citenamefont {Kim}}]{Go-Kim-CorrelationEffects3D-2012}%
  \BibitemOpen
  \bibfield  {author} {\bibinfo {author} {\bibfnamefont {A.}~\bibnamefont {Go}}, \bibinfo {author} {\bibfnamefont {W.}~\bibnamefont {{Witczak-Krempa}}}, \bibinfo {author} {\bibfnamefont {G.~S.}\ \bibnamefont {Jeon}}, \bibinfo {author} {\bibfnamefont {K.}~\bibnamefont {Park}},\ and\ \bibinfo {author} {\bibfnamefont {Y.~B.}\ \bibnamefont {Kim}},\ }\bibfield  {title} {\bibinfo {title} {Correlation {{Effects}} on {{3D Topological Phases}}: {{From Bulk}} to {{Boundary}}},\ }\href {https://doi.org/10.1103/PhysRevLett.109.066401} {\bibfield  {journal} {\bibinfo  {journal} {Phys. Rev. Lett.}\ }\textbf {\bibinfo {volume} {109}},\ \bibinfo {pages} {066401} (\bibinfo {year} {2012})}\BibitemShut {NoStop}%
\bibitem [{\citenamefont {Wan}\ \emph {et~al.}(2012)\citenamefont {Wan}, \citenamefont {Vishwanath},\ and\ \citenamefont {Savrasov}}]{Wan-Savrasov-ComputationalDesignAxion-2012}%
  \BibitemOpen
  \bibfield  {author} {\bibinfo {author} {\bibfnamefont {X.}~\bibnamefont {Wan}}, \bibinfo {author} {\bibfnamefont {A.}~\bibnamefont {Vishwanath}},\ and\ \bibinfo {author} {\bibfnamefont {S.~Y.}\ \bibnamefont {Savrasov}},\ }\bibfield  {title} {\bibinfo {title} {Computational design of axion insulators based on $5d$ spinel compounds},\ }\href {https://doi.org/10.1103/PhysRevLett.108.146601} {\bibfield  {journal} {\bibinfo  {journal} {Phys. Rev. Lett.}\ }\textbf {\bibinfo {volume} {108}},\ \bibinfo {pages} {146601} (\bibinfo {year} {2012})}\BibitemShut {NoStop}%
\bibitem [{\citenamefont {Machida}\ \emph {et~al.}(2010)\citenamefont {Machida}, \citenamefont {Nakatsuji}, \citenamefont {Onoda}, \citenamefont {Tayama},\ and\ \citenamefont {Sakakibara}}]{Machida-Sakakibara-TimereversalSymmetryBreaking-2010}%
  \BibitemOpen
  \bibfield  {author} {\bibinfo {author} {\bibfnamefont {Y.}~\bibnamefont {Machida}}, \bibinfo {author} {\bibfnamefont {S.}~\bibnamefont {Nakatsuji}}, \bibinfo {author} {\bibfnamefont {S.}~\bibnamefont {Onoda}}, \bibinfo {author} {\bibfnamefont {T.}~\bibnamefont {Tayama}},\ and\ \bibinfo {author} {\bibfnamefont {T.}~\bibnamefont {Sakakibara}},\ }\bibfield  {title} {\bibinfo {title} {Time-reversal symmetry breaking and spontaneous {{Hall}} effect without magnetic dipole order},\ }\href {https://doi.org/10.1038/nature08680} {\bibfield  {journal} {\bibinfo  {journal} {Nature}\ }\textbf {\bibinfo {volume} {463}},\ \bibinfo {pages} {210} (\bibinfo {year} {2010})}\BibitemShut {NoStop}%
\bibitem [{\citenamefont {Laughlin}(1988)}]{Laughlin-Laughlin-RelationshipHighTemperatureSuperconductivity-1988}%
  \BibitemOpen
  \bibfield  {author} {\bibinfo {author} {\bibfnamefont {R.~B.}\ \bibnamefont {Laughlin}},\ }\bibfield  {title} {\bibinfo {title} {The {{Relationship Between High-Temperature Superconductivity}} and the {{Fractional Quantum Hall Effect}}},\ }\href {https://doi.org/10.1126/science.242.4878.525} {\bibfield  {journal} {\bibinfo  {journal} {Science}\ }\textbf {\bibinfo {volume} {242}},\ \bibinfo {pages} {525} (\bibinfo {year} {1988})}\BibitemShut {NoStop}%
\bibitem [{\citenamefont {Baskaran}\ and\ \citenamefont {Anderson}(1988)}]{Baskaran-Anderson-GaugeTheoryHightemperature-1988}%
  \BibitemOpen
  \bibfield  {author} {\bibinfo {author} {\bibfnamefont {G.}~\bibnamefont {Baskaran}}\ and\ \bibinfo {author} {\bibfnamefont {P.~W.}\ \bibnamefont {Anderson}},\ }\bibfield  {title} {\bibinfo {title} {Gauge theory of high-temperature superconductors and strongly correlated {{Fermi}} systems},\ }\href {https://doi.org/10.1103/PhysRevB.37.580} {\bibfield  {journal} {\bibinfo  {journal} {Phys. Rev. B}\ }\textbf {\bibinfo {volume} {37}},\ \bibinfo {pages} {580} (\bibinfo {year} {1988})}\BibitemShut {NoStop}%
\bibitem [{\citenamefont {Wen}\ \emph {et~al.}(1989)\citenamefont {Wen}, \citenamefont {Wilczek},\ and\ \citenamefont {Zee}}]{Wen-Zee-ChiralSpinStates-1989}%
  \BibitemOpen
  \bibfield  {author} {\bibinfo {author} {\bibfnamefont {X.~G.}\ \bibnamefont {Wen}}, \bibinfo {author} {\bibfnamefont {F.}~\bibnamefont {Wilczek}},\ and\ \bibinfo {author} {\bibfnamefont {A.}~\bibnamefont {Zee}},\ }\bibfield  {title} {\bibinfo {title} {Chiral spin states and superconductivity},\ }\href {https://doi.org/10.1103/PhysRevB.39.11413} {\bibfield  {journal} {\bibinfo  {journal} {Phys. Rev. B}\ }\textbf {\bibinfo {volume} {39}},\ \bibinfo {pages} {11413} (\bibinfo {year} {1989})}\BibitemShut {NoStop}%
\bibitem [{\citenamefont {Paoletti}\ \emph {et~al.}(2025)\citenamefont {Paoletti}, \citenamefont {Guerci}, \citenamefont {Sangiovanni}, \citenamefont {Seifert},\ and\ \citenamefont {K{\"o}nig}}]{Paoletti-Konig-TopologicallyEnabledSuperconductivity-2025}%
  \BibitemOpen
  \bibfield  {author} {\bibinfo {author} {\bibfnamefont {F.}~\bibnamefont {Paoletti}}, \bibinfo {author} {\bibfnamefont {D.}~\bibnamefont {Guerci}}, \bibinfo {author} {\bibfnamefont {G.}~\bibnamefont {Sangiovanni}}, \bibinfo {author} {\bibfnamefont {U.~F.~P.}\ \bibnamefont {Seifert}},\ and\ \bibinfo {author} {\bibfnamefont {E.~J.}\ \bibnamefont {K{\"o}nig}},\ }\href {https://doi.org/10.48550/arXiv.2504.13166} {\bibinfo {title} {Topologically enabled superconductivity: Possible implications for rhombohedral graphene}} (\bibinfo {year} {2025}),\ \Eprint {https://arxiv.org/abs/2504.13166} {arXiv:2504.13166 [cond-mat]} \BibitemShut {NoStop}%
\bibitem [{\citenamefont {Shi}\ and\ \citenamefont {Senthil}(2025)}]{Shi-Senthil-DopingFractionalQuantum-2025}%
  \BibitemOpen
  \bibfield  {author} {\bibinfo {author} {\bibfnamefont {Z.~D.}\ \bibnamefont {Shi}}\ and\ \bibinfo {author} {\bibfnamefont {T.}~\bibnamefont {Senthil}},\ }\bibfield  {title} {\bibinfo {title} {Doping a {{Fractional Quantum Anomalous Hall Insulator}}},\ }\href {https://doi.org/10.1103/kcm5-hx56} {\bibfield  {journal} {\bibinfo  {journal} {Phys. Rev. X}\ }\textbf {\bibinfo {volume} {15}},\ \bibinfo {pages} {031069} (\bibinfo {year} {2025})}\BibitemShut {NoStop}%
\bibitem [{\citenamefont {Polyakov}(1977)}]{Polyakov-Polyakov-QuarkConfinementTopology-1977}%
  \BibitemOpen
  \bibfield  {author} {\bibinfo {author} {\bibfnamefont {A.~M.}\ \bibnamefont {Polyakov}},\ }\bibfield  {title} {\bibinfo {title} {Quark confinement and topology of gauge theories},\ }\href {https://doi.org/10.1016/0550-3213(77)90086-4} {\bibfield  {journal} {\bibinfo  {journal} {Nuclear Physics B}\ }\textbf {\bibinfo {volume} {120}},\ \bibinfo {pages} {429} (\bibinfo {year} {1977})}\BibitemShut {NoStop}%
\bibitem [{\citenamefont {Kleinert}\ \emph {et~al.}(2002)\citenamefont {Kleinert}, \citenamefont {Nogueira},\ and\ \citenamefont {Sudbø}}]{Kleinert-Sudbo-DeconfinementTransitionThreeDimensional-2002}%
  \BibitemOpen
  \bibfield  {author} {\bibinfo {author} {\bibfnamefont {H.}~\bibnamefont {Kleinert}}, \bibinfo {author} {\bibfnamefont {F.~S.}\ \bibnamefont {Nogueira}},\ and\ \bibinfo {author} {\bibfnamefont {A.}~\bibnamefont {Sudbø}},\ }\bibfield  {title} {\bibinfo {title} {Deconfinement transition in three-dimensional compact {$U(1)$} gauge theories coupled to matter fields},\ }\href {https://doi.org/10.1103/PhysRevLett.88.232001} {\bibfield  {journal} {\bibinfo  {journal} {Phys. Rev. Lett.}\ }\textbf {\bibinfo {volume} {88}},\ \bibinfo {pages} {232001} (\bibinfo {year} {2002})}\BibitemShut {NoStop}%
\bibitem [{\citenamefont {Kleinert}\ \emph {et~al.}(2003)\citenamefont {Kleinert}, \citenamefont {Nogueira},\ and\ \citenamefont {Sudb{\o}}}]{Kleinert-Sudbo-KosterlitzThoulessDeconfinement-2003}%
  \BibitemOpen
  \bibfield  {author} {\bibinfo {author} {\bibfnamefont {H.}~\bibnamefont {Kleinert}}, \bibinfo {author} {\bibfnamefont {F.~S.}\ \bibnamefont {Nogueira}},\ and\ \bibinfo {author} {\bibfnamefont {A.}~\bibnamefont {Sudb{\o}}},\ }\bibfield  {title} {\bibinfo {title} {Kosterlitz--{{Thouless-like}} deconfinement mechanism in the (2+1)-dimensional {{Abelian Higgs}} model},\ }\href {https://doi.org/10.1016/S0550-3213(03)00453-X} {\bibfield  {journal} {\bibinfo  {journal} {Nuclear Physics B}\ }\textbf {\bibinfo {volume} {666}},\ \bibinfo {pages} {361} (\bibinfo {year} {2003})}\BibitemShut {NoStop}%
\bibitem [{\citenamefont {Mazzilli}\ \emph {et~al.}(2023)\citenamefont {Mazzilli}, \citenamefont {Levchenko},\ and\ \citenamefont {K{\"o}nig}}]{Mazzilli-Konig-DragResistanceMediated-2023}%
  \BibitemOpen
  \bibfield  {author} {\bibinfo {author} {\bibfnamefont {R.}~\bibnamefont {Mazzilli}}, \bibinfo {author} {\bibfnamefont {A.}~\bibnamefont {Levchenko}},\ and\ \bibinfo {author} {\bibfnamefont {E.~J.}\ \bibnamefont {K{\"o}nig}},\ }\bibfield  {title} {\bibinfo {title} {Drag resistance mediated by quantum spin liquids},\ }\href {https://doi.org/10.1103/PhysRevB.108.014425} {\bibfield  {journal} {\bibinfo  {journal} {Phys. Rev. B}\ }\textbf {\bibinfo {volume} {108}},\ \bibinfo {pages} {014425} (\bibinfo {year} {2023})}\BibitemShut {NoStop}%
\bibitem [{\citenamefont {Werman}\ \emph {et~al.}(2018)\citenamefont {Werman}, \citenamefont {Chatterjee}, \citenamefont {Morampudi},\ and\ \citenamefont {Berg}}]{Werman-Berg-SignaturesFractionalizationSpin-2018}%
  \BibitemOpen
  \bibfield  {author} {\bibinfo {author} {\bibfnamefont {Y.}~\bibnamefont {Werman}}, \bibinfo {author} {\bibfnamefont {S.}~\bibnamefont {Chatterjee}}, \bibinfo {author} {\bibfnamefont {S.~C.}\ \bibnamefont {Morampudi}},\ and\ \bibinfo {author} {\bibfnamefont {E.}~\bibnamefont {Berg}},\ }\bibfield  {title} {\bibinfo {title} {Signatures of {{Fractionalization}} in {{Spin Liquids}} from {{Interlayer Thermal Transport}}},\ }\href {https://doi.org/10.1103/PhysRevX.8.031064} {\bibfield  {journal} {\bibinfo  {journal} {Phys. Rev. X}\ }\textbf {\bibinfo {volume} {8}},\ \bibinfo {pages} {031064} (\bibinfo {year} {2018})}\BibitemShut {NoStop}%
\bibitem [{\citenamefont {Levchenko}\ \emph {et~al.}(2022)\citenamefont {Levchenko}, \citenamefont {Li},\ and\ \citenamefont {Andreev}}]{Levchenko-Andreev-FluctuationdrivenThermalTransport-2022}%
  \BibitemOpen
  \bibfield  {author} {\bibinfo {author} {\bibfnamefont {A.}~\bibnamefont {Levchenko}}, \bibinfo {author} {\bibfnamefont {S.}~\bibnamefont {Li}},\ and\ \bibinfo {author} {\bibfnamefont {A.~V.}\ \bibnamefont {Andreev}},\ }\bibfield  {title} {\bibinfo {title} {Fluctuation-driven thermal transport in graphene double-layers at charge neutrality},\ }\href {https://doi.org/10.1103/PhysRevB.106.125304} {\bibfield  {journal} {\bibinfo  {journal} {Phys. Rev. B}\ }\textbf {\bibinfo {volume} {106}},\ \bibinfo {pages} {125304} (\bibinfo {year} {2022})}\BibitemShut {NoStop}%
\bibitem [{\citenamefont {Aslamazov}\ and\ \citenamefont {Larkin}(1968)}]{Aslamazov-Larkin-EffectFluctuationsProperties-1968}%
  \BibitemOpen
  \bibfield  {author} {\bibinfo {author} {\bibfnamefont {L.~G.}\ \bibnamefont {Aslamazov}}\ and\ \bibinfo {author} {\bibfnamefont {A.~I.}\ \bibnamefont {Larkin}},\ }\bibfield  {title} {\bibinfo {title} {Effect of {{Fluctuations}} on the {{Properties}} of a {{Superconductor Above}} the {{Critical Temperature}}},\ }\href {https://doi.org/10.1142/9789814317344_0004} {\bibfield  {journal} {\bibinfo  {journal} {Sov. Phys. Solid State}\ }\textbf {\bibinfo {volume} {10}},\ \bibinfo {pages} {875} (\bibinfo {year} {1968})}\BibitemShut {NoStop}%
\bibitem [{\citenamefont {Larkin}\ and\ \citenamefont {Varlamov}(2005)}]{Larkin-Varlamov-TheoryFluctuationsSuperconductors-2005}%
  \BibitemOpen
  \bibfield  {author} {\bibinfo {author} {\bibfnamefont {A.}~\bibnamefont {Larkin}}\ and\ \bibinfo {author} {\bibfnamefont {A.~A.}\ \bibnamefont {Varlamov}},\ }\href@noop {} {\emph {\bibinfo {title} {Theory of Fluctuations in Superconductors}}},\ \bibinfo {series} {Oxford Science Publications}\ No.\ \bibinfo {number} {127}\ (\bibinfo  {publisher} {Oxford University Press},\ \bibinfo {year} {2005})\BibitemShut {NoStop}%
\bibitem [{\citenamefont {Boyack}(2018)}]{Boyack-Boyack-RestoringGaugeInvariance-2018}%
  \BibitemOpen
  \bibfield  {author} {\bibinfo {author} {\bibfnamefont {R.}~\bibnamefont {Boyack}},\ }\bibfield  {title} {\bibinfo {title} {Restoring gauge invariance in conventional fluctuation corrections to a superconductor},\ }\href {https://doi.org/10.1103/PhysRevB.98.184504} {\bibfield  {journal} {\bibinfo  {journal} {Phys. Rev. B}\ }\textbf {\bibinfo {volume} {98}},\ \bibinfo {pages} {184504} (\bibinfo {year} {2018})},\ \Eprint {https://arxiv.org/abs/1806.02438v2} {arXiv:1806.02438v2 [cond-mat]} \BibitemShut {NoStop}%
\bibitem [{\citenamefont {Lundemo}\ and\ \citenamefont {Sudb{\o}}(2026{\natexlab{a}})}]{Lundemo-Sudbo-FluctuationConductivityUltraclean-2026b}%
  \BibitemOpen
  \bibfield  {author} {\bibinfo {author} {\bibfnamefont {S.~D.}\ \bibnamefont {Lundemo}}\ and\ \bibinfo {author} {\bibfnamefont {A.}~\bibnamefont {Sudb{\o}}},\ }\bibfield  {title} {\bibinfo {title} {Fluctuation conductivity in ultraclean multicomponent superconductors},\ }\href {https://doi.org/10.1103/wkpv-myfn} {\bibfield  {journal} {\bibinfo  {journal} {Phys. Rev. B}\ }\textbf {\bibinfo {volume} {113}},\ \bibinfo {pages} {184504} (\bibinfo {year} {2026}{\natexlab{a}})}\BibitemShut {NoStop}%
\bibitem [{\citenamefont {Raghu}\ \emph {et~al.}(2010)\citenamefont {Raghu}, \citenamefont {Chung}, \citenamefont {Qi},\ and\ \citenamefont {Zhang}}]{Raghu-Zhang-CollectiveModesHelical-2010}%
  \BibitemOpen
  \bibfield  {author} {\bibinfo {author} {\bibfnamefont {S.}~\bibnamefont {Raghu}}, \bibinfo {author} {\bibfnamefont {S.~B.}\ \bibnamefont {Chung}}, \bibinfo {author} {\bibfnamefont {X.-L.}\ \bibnamefont {Qi}},\ and\ \bibinfo {author} {\bibfnamefont {S.-C.}\ \bibnamefont {Zhang}},\ }\bibfield  {title} {\bibinfo {title} {Collective {{Modes}} of a {{Helical Liquid}}},\ }\href {https://doi.org/10.1103/PhysRevLett.104.116401} {\bibfield  {journal} {\bibinfo  {journal} {Phys. Rev. Lett.}\ }\textbf {\bibinfo {volume} {104}},\ \bibinfo {pages} {116401} (\bibinfo {year} {2010})}\BibitemShut {NoStop}%
\bibitem [{\citenamefont {Luttinger}(1964)}]{Luttinger-Luttinger-TheoryThermalTransport-1964}%
  \BibitemOpen
  \bibfield  {author} {\bibinfo {author} {\bibfnamefont {J.~M.}\ \bibnamefont {Luttinger}},\ }\bibfield  {title} {\bibinfo {title} {Theory of {{Thermal Transport Coefficients}}},\ }\href {https://doi.org/10.1103/PhysRev.135.A1505} {\bibfield  {journal} {\bibinfo  {journal} {Phys. Rev.}\ }\textbf {\bibinfo {volume} {135}},\ \bibinfo {pages} {A1505} (\bibinfo {year} {1964})}\BibitemShut {NoStop}%
\bibitem [{\citenamefont {Gromov}\ and\ \citenamefont {Abanov}(2015)}]{Gromov-Abanov-ThermalHallEffect-2015}%
  \BibitemOpen
  \bibfield  {author} {\bibinfo {author} {\bibfnamefont {A.}~\bibnamefont {Gromov}}\ and\ \bibinfo {author} {\bibfnamefont {A.~G.}\ \bibnamefont {Abanov}},\ }\bibfield  {title} {\bibinfo {title} {Thermal {{Hall Effect}} and {{Geometry}} with {{Torsion}}},\ }\href {https://doi.org/10.1103/PhysRevLett.114.016802} {\bibfield  {journal} {\bibinfo  {journal} {Phys. Rev. Lett.}\ }\textbf {\bibinfo {volume} {114}},\ \bibinfo {pages} {016802} (\bibinfo {year} {2015})}\BibitemShut {NoStop}%
\bibitem [{\citenamefont {Altland}\ and\ \citenamefont {Simons}(2023)}]{Altland-Simons-CondensedMatterField-2023}%
  \BibitemOpen
  \bibfield  {author} {\bibinfo {author} {\bibfnamefont {A.}~\bibnamefont {Altland}}\ and\ \bibinfo {author} {\bibfnamefont {B.}~\bibnamefont {Simons}},\ }\href {https://doi.org/10.1017/9781108781244} {\emph {\bibinfo {title} {Condensed Matter Field Theory}}},\ \bibinfo {edition} {third edition}\ ed.\ (\bibinfo  {publisher} {Cambridge University Press},\ \bibinfo {year} {2023})\BibitemShut {NoStop}%
\bibitem [{\citenamefont {He}\ and\ \citenamefont {Levin}(2014)}]{He-Levin-EstablishingConservationLaws-2014}%
  \BibitemOpen
  \bibfield  {author} {\bibinfo {author} {\bibfnamefont {Y.}~\bibnamefont {He}}\ and\ \bibinfo {author} {\bibfnamefont {K.}~\bibnamefont {Levin}},\ }\bibfield  {title} {\bibinfo {title} {Establishing conservation laws in pair-correlated many-body theories: $t$-matrix approaches},\ }\href {https://doi.org/10.1103/PhysRevB.89.035106} {\bibfield  {journal} {\bibinfo  {journal} {Phys. Rev. B}\ }\textbf {\bibinfo {volume} {89}},\ \bibinfo {pages} {035106} (\bibinfo {year} {2014})}\BibitemShut {NoStop}%
\bibitem [{\citenamefont {Tatara}(2015)}]{Tatara-Tatara-ThermalVectorPotential-2015}%
  \BibitemOpen
  \bibfield  {author} {\bibinfo {author} {\bibfnamefont {G.}~\bibnamefont {Tatara}},\ }\bibfield  {title} {\bibinfo {title} {Thermal {{Vector Potential Theory}} of {{Transport Induced}} by a {{Temperature Gradient}}},\ }\href {https://doi.org/10.1103/PhysRevLett.114.196601} {\bibfield  {journal} {\bibinfo  {journal} {Phys. Rev. Lett.}\ }\textbf {\bibinfo {volume} {114}},\ \bibinfo {pages} {196601} (\bibinfo {year} {2015})}\BibitemShut {NoStop}%
\bibitem [{\citenamefont {Saleem}(2024)}]{Saleem-Saleem-KeldyshTheoryThermal-2024}%
  \BibitemOpen
  \bibfield  {author} {\bibinfo {author} {\bibfnamefont {L.}~\bibnamefont {Saleem}},\ }\bibfield  {title} {\bibinfo {title} {Keldysh theory of thermal transport in multiband {{Hamiltonians}}},\ }\bibfield  {journal} {\bibinfo  {journal} {Phys. Rev. B}\ }\textbf {\bibinfo {volume} {109}},\ \href {https://doi.org/10.1103/PhysRevB.109.134415} {10.1103/PhysRevB.109.134415} (\bibinfo {year} {2024})\BibitemShut {NoStop}%
\bibitem [{\citenamefont {Boyack}\ and\ \citenamefont {Lopes}(2020)}]{Boyack-Lopes-ElectromagneticResponseSuperconductors-2020}%
  \BibitemOpen
  \bibfield  {author} {\bibinfo {author} {\bibfnamefont {R.}~\bibnamefont {Boyack}}\ and\ \bibinfo {author} {\bibfnamefont {P.~L. e.~S.}\ \bibnamefont {Lopes}},\ }\bibfield  {title} {\bibinfo {title} {Electromagnetic response of superconductors in the presence of multiple collective modes},\ }\href {https://doi.org/10.1103/PhysRevB.101.094509} {\bibfield  {journal} {\bibinfo  {journal} {Phys. Rev. B}\ }\textbf {\bibinfo {volume} {101}},\ \bibinfo {pages} {094509} (\bibinfo {year} {2020})}\BibitemShut {NoStop}%
\bibitem [{\citenamefont {Kovtun}(2012)}]{Kovtun-Kovtun-LecturesHydrodynamicFluctuations-2012}%
  \BibitemOpen
  \bibfield  {author} {\bibinfo {author} {\bibfnamefont {P.}~\bibnamefont {Kovtun}},\ }\bibfield  {title} {\bibinfo {title} {Lectures on hydrodynamic fluctuations in relativistic theories},\ }\href {https://doi.org/10.1088/1751-8113/45/47/473001} {\bibfield  {journal} {\bibinfo  {journal} {J. Phys. A: Math. Theor.}\ }\textbf {\bibinfo {volume} {45}},\ \bibinfo {pages} {473001} (\bibinfo {year} {2012})},\ \Eprint {https://arxiv.org/abs/1205.5040} {arXiv:1205.5040 [hep-th]} \BibitemShut {NoStop}%
\bibitem [{\citenamefont {Herzog}(2009)}]{Herzog-Herzog-LecturesHolographicSuperfluidity-2009}%
  \BibitemOpen
  \bibfield  {author} {\bibinfo {author} {\bibfnamefont {C.~P.}\ \bibnamefont {Herzog}},\ }\bibfield  {title} {\bibinfo {title} {Lectures on {{Holographic Superfluidity}} and {{Superconductivity}}},\ }\href {https://doi.org/10.1088/1751-8113/42/34/343001} {\bibfield  {journal} {\bibinfo  {journal} {J. Phys. A: Math. Theor.}\ }\textbf {\bibinfo {volume} {42}},\ \bibinfo {pages} {343001} (\bibinfo {year} {2009})},\ \Eprint {https://arxiv.org/abs/0904.1975} {arXiv:0904.1975 [hep-th]} \BibitemShut {NoStop}%
\bibitem [{\citenamefont {Narozhny}\ and\ \citenamefont {Levchenko}(2016)}]{Narozhny-Levchenko-CoulombDrag-2016}%
  \BibitemOpen
  \bibfield  {author} {\bibinfo {author} {\bibfnamefont {B.~N.}\ \bibnamefont {Narozhny}}\ and\ \bibinfo {author} {\bibfnamefont {A.}~\bibnamefont {Levchenko}},\ }\bibfield  {title} {\bibinfo {title} {Coulomb drag},\ }\href {https://doi.org/10.1103/RevModPhys.88.025003} {\bibfield  {journal} {\bibinfo  {journal} {Rev. Mod. Phys.}\ }\textbf {\bibinfo {volume} {88}},\ \bibinfo {pages} {025003} (\bibinfo {year} {2016})}\BibitemShut {NoStop}%
\bibitem [{\citenamefont {Lundemo}\ and\ \citenamefont {Sudb{\o}}(2026{\natexlab{b}})}]{Lundemo-Sudbo-DivergentSpinConductivity-2026}%
  \BibitemOpen
  \bibfield  {author} {\bibinfo {author} {\bibfnamefont {S.~D.}\ \bibnamefont {Lundemo}}\ and\ \bibinfo {author} {\bibfnamefont {A.}~\bibnamefont {Sudb{\o}}},\ }\href {https://doi.org/10.48550/arXiv.2604.14286} {\bibinfo {title} {Divergent spin conductivity on the verge of ferromagnetic quantum criticality}} (\bibinfo {year} {2026}{\natexlab{b}}),\ \Eprint {https://arxiv.org/abs/2604.14286} {arXiv:2604.14286 [cond-mat.str-el]} \BibitemShut {NoStop}%
\bibitem [{\citenamefont {Kamenev}\ and\ \citenamefont {Oreg}(1995)}]{Kamenev-Oreg-CoulombDragNormal-1995}%
  \BibitemOpen
  \bibfield  {author} {\bibinfo {author} {\bibfnamefont {A.}~\bibnamefont {Kamenev}}\ and\ \bibinfo {author} {\bibfnamefont {Y.}~\bibnamefont {Oreg}},\ }\bibfield  {title} {\bibinfo {title} {Coulomb drag in normal metals and superconductors: {{Diagrammatic}} approach},\ }\href {https://doi.org/10.1103/PhysRevB.52.7516} {\bibfield  {journal} {\bibinfo  {journal} {Phys. Rev. B}\ }\textbf {\bibinfo {volume} {52}},\ \bibinfo {pages} {7516} (\bibinfo {year} {1995})}\BibitemShut {NoStop}%
\bibitem [{\citenamefont {Kim}\ and\ \citenamefont {Millis}(1999)}]{Kim-Millis-GaugeDragHalffilled-1999a}%
  \BibitemOpen
  \bibfield  {author} {\bibinfo {author} {\bibfnamefont {Y.~B.}\ \bibnamefont {Kim}}\ and\ \bibinfo {author} {\bibfnamefont {A.~J.}\ \bibnamefont {Millis}},\ }\bibfield  {title} {\bibinfo {title} {Gauge drag between half-filled {{Landau}} levels},\ }\href {https://doi.org/10.1016/S1386-9477(99)00013-2} {\bibfield  {journal} {\bibinfo  {journal} {Physica E: Low-dimensional Systems and Nanostructures}\ }\textbf {\bibinfo {volume} {4}},\ \bibinfo {pages} {171} (\bibinfo {year} {1999})}\BibitemShut {NoStop}%
\bibitem [{\citenamefont {Kim}\ \emph {et~al.}(2001)\citenamefont {Kim}, \citenamefont {Nayak}, \citenamefont {Demler}, \citenamefont {Read},\ and\ \citenamefont {Das~Sarma}}]{Kim-DasSarma-BilayerPairedQuantum-2001}%
  \BibitemOpen
  \bibfield  {author} {\bibinfo {author} {\bibfnamefont {Y.~B.}\ \bibnamefont {Kim}}, \bibinfo {author} {\bibfnamefont {C.}~\bibnamefont {Nayak}}, \bibinfo {author} {\bibfnamefont {E.}~\bibnamefont {Demler}}, \bibinfo {author} {\bibfnamefont {N.}~\bibnamefont {Read}},\ and\ \bibinfo {author} {\bibfnamefont {S.}~\bibnamefont {Das~Sarma}},\ }\bibfield  {title} {\bibinfo {title} {Bilayer paired quantum {{Hall}} states and {{Coulomb}} drag},\ }\href {https://doi.org/10.1103/PhysRevB.63.205315} {\bibfield  {journal} {\bibinfo  {journal} {Phys. Rev. B}\ }\textbf {\bibinfo {volume} {63}},\ \bibinfo {pages} {205315} (\bibinfo {year} {2001})}\BibitemShut {NoStop}%
\bibitem [{\citenamefont {Ussishkin}\ and\ \citenamefont {Stern}(1997)}]{Ussishkin-Stern-CoulombDragCompressible-1997}%
  \BibitemOpen
  \bibfield  {author} {\bibinfo {author} {\bibfnamefont {I.}~\bibnamefont {Ussishkin}}\ and\ \bibinfo {author} {\bibfnamefont {A.}~\bibnamefont {Stern}},\ }\bibfield  {title} {\bibinfo {title} {Coulomb drag in compressible quantum {{Hall}} states},\ }\href {https://doi.org/10.1103/PhysRevB.56.4013} {\bibfield  {journal} {\bibinfo  {journal} {Phys. Rev. B}\ }\textbf {\bibinfo {volume} {56}},\ \bibinfo {pages} {4013} (\bibinfo {year} {1997})}\BibitemShut {NoStop}%
\bibitem [{\citenamefont {Sakhi}(1997)}]{Sakhi-Sakhi-CoulombDragDoublelayer-1997}%
  \BibitemOpen
  \bibfield  {author} {\bibinfo {author} {\bibfnamefont {S.}~\bibnamefont {Sakhi}},\ }\bibfield  {title} {\bibinfo {title} {Coulomb drag in double-layer electron systems at even-denominator filling factors},\ }\href {https://doi.org/10.1103/PhysRevB.56.4098} {\bibfield  {journal} {\bibinfo  {journal} {Phys. Rev. B}\ }\textbf {\bibinfo {volume} {56}},\ \bibinfo {pages} {4098} (\bibinfo {year} {1997})}\BibitemShut {NoStop}%
\bibitem [{\citenamefont {Kim}\ \emph {et~al.}(1994)\citenamefont {Kim}, \citenamefont {Furusaki}, \citenamefont {Wen},\ and\ \citenamefont {Lee}}]{Kim-Lee-GaugeinvariantResponseFunctions-1994}%
  \BibitemOpen
  \bibfield  {author} {\bibinfo {author} {\bibfnamefont {Y.~B.}\ \bibnamefont {Kim}}, \bibinfo {author} {\bibfnamefont {A.}~\bibnamefont {Furusaki}}, \bibinfo {author} {\bibfnamefont {X.-G.}\ \bibnamefont {Wen}},\ and\ \bibinfo {author} {\bibfnamefont {P.~A.}\ \bibnamefont {Lee}},\ }\bibfield  {title} {\bibinfo {title} {Gauge-invariant response functions of fermions coupled to a gauge field},\ }\href {https://doi.org/10.1103/PhysRevB.50.17917} {\bibfield  {journal} {\bibinfo  {journal} {Phys. Rev. B}\ }\textbf {\bibinfo {volume} {50}},\ \bibinfo {pages} {17917} (\bibinfo {year} {1994})}\BibitemShut {NoStop}%
\bibitem [{\citenamefont {Nave}\ and\ \citenamefont {Lee}(2007)}]{Nave-Lee-TransportPropertiesSpinon-2007a}%
  \BibitemOpen
  \bibfield  {author} {\bibinfo {author} {\bibfnamefont {C.~P.}\ \bibnamefont {Nave}}\ and\ \bibinfo {author} {\bibfnamefont {P.~A.}\ \bibnamefont {Lee}},\ }\bibfield  {title} {\bibinfo {title} {Transport properties of a spinon {{Fermi}} surface coupled to a {{U}}(1) gauge field},\ }\href {https://doi.org/10.1103/PhysRevB.76.235124} {\bibfield  {journal} {\bibinfo  {journal} {Phys. Rev. B}\ }\textbf {\bibinfo {volume} {76}},\ \bibinfo {pages} {235124} (\bibinfo {year} {2007})}\BibitemShut {NoStop}%
\bibitem [{\citenamefont {Altshuler}\ \emph {et~al.}(1994)\citenamefont {Altshuler}, \citenamefont {Ioffe},\ and\ \citenamefont {Millis}}]{Altshuler-Millis-LowenergyPropertiesFermions-1994}%
  \BibitemOpen
  \bibfield  {author} {\bibinfo {author} {\bibfnamefont {B.~L.}\ \bibnamefont {Altshuler}}, \bibinfo {author} {\bibfnamefont {L.~B.}\ \bibnamefont {Ioffe}},\ and\ \bibinfo {author} {\bibfnamefont {A.~J.}\ \bibnamefont {Millis}},\ }\bibfield  {title} {\bibinfo {title} {Low-energy properties of fermions with singular interactions},\ }\href {https://doi.org/10.1103/PhysRevB.50.14048} {\bibfield  {journal} {\bibinfo  {journal} {Phys. Rev. B}\ }\textbf {\bibinfo {volume} {50}},\ \bibinfo {pages} {14048} (\bibinfo {year} {1994})}\BibitemShut {NoStop}%
\bibitem [{\citenamefont {Lee}(2009)}]{Lee-Lee-LowenergyEffectiveTheory-2009}%
  \BibitemOpen
  \bibfield  {author} {\bibinfo {author} {\bibfnamefont {S.-S.}\ \bibnamefont {Lee}},\ }\bibfield  {title} {\bibinfo {title} {Low-energy effective theory of fermi surface coupled with {U(1)} gauge field in $2+1$ dimensions},\ }\href {https://doi.org/10.1103/PhysRevB.80.165102} {\bibfield  {journal} {\bibinfo  {journal} {Phys. Rev. B}\ }\textbf {\bibinfo {volume} {80}},\ \bibinfo {pages} {165102} (\bibinfo {year} {2009})}\BibitemShut {NoStop}%
\bibitem [{\citenamefont {Metlitski}\ and\ \citenamefont {Sachdev}(2010)}]{Metlitski-Sachdev-QuantumPhaseTransitions-2010}%
  \BibitemOpen
  \bibfield  {author} {\bibinfo {author} {\bibfnamefont {M.~A.}\ \bibnamefont {Metlitski}}\ and\ \bibinfo {author} {\bibfnamefont {S.}~\bibnamefont {Sachdev}},\ }\bibfield  {title} {\bibinfo {title} {Quantum phase transitions of metals in two spatial dimensions. {{I}}. {{Ising-nematic}} order},\ }\href {https://doi.org/10.1103/PhysRevB.82.075127} {\bibfield  {journal} {\bibinfo  {journal} {Phys. Rev. B}\ }\textbf {\bibinfo {volume} {82}},\ \bibinfo {pages} {075127} (\bibinfo {year} {2010})}\BibitemShut {NoStop}%
\bibitem [{\citenamefont {Schrieffer}(1999)}]{Schrieffer-Schrieffer-TheorySuperconductivity-1999}%
  \BibitemOpen
  \bibfield  {author} {\bibinfo {author} {\bibfnamefont {J.~R.}\ \bibnamefont {Schrieffer}},\ }\href@noop {} {\emph {\bibinfo {title} {Theory {{Of Superconductivity}}}}}\ (\bibinfo  {publisher} {Avalon Publishing},\ \bibinfo {year} {1999})\BibitemShut {NoStop}%
\end{thebibliography}%
\end{document}